\documentclass[12pt]{article}

\usepackage{amsmath,amsfonts}
\usepackage{amssymb}
\usepackage{amsthm}
\usepackage{times,txfonts}
 
\usepackage{xcolor} 
  
\usepackage{authblk}
\usepackage{graphicx,color}
\usepackage{pict2e}

\newtheorem{thm}{Theorem}[section]
\newtheorem{prop}[thm]{Proposition}
\newtheorem{cor}[thm]{Corollary}
\newtheorem{lemma}[thm]{Lemma}

\newtheorem{remark}[thm]{\it Remark}

\newtheorem*{note}{\it Note}

\numberwithin{equation}{section}

\def\pf{\noindent{\it Proof.} \ }

\def\qed{\hfill $\square$}

\DeclareMathOperator{\Cas}{Cas}
\DeclareMathOperator{\Wron}{Wr}

\makeatletter
\renewenvironment{thebibliography}[1]
{\section*{\refname\@mkboth{\refname}{\refname}}%
   \list{\@biblabel{\@arabic\c@enumiv}}%
        {\settowidth\labelwidth{\@biblabel{#1}}%
         \leftmargin\labelwidth
         \advance\leftmargin\labelsep
	 \setlength\itemsep{0pt}%\UTF{0081}\UTF{00A9}control this parameter
         \@openbib@code
         \usecounter{enumiv}%
         \let\p@enumiv\@empty
         \renewcommand\theenumiv{\@arabic\c@enumiv}}%
   \sloppy
   \clubpenalty4000
   \@clubpenalty\clubpenalty
   \widowpenalty4000%
   \sfcode`\.\@m}
  {\def\@noitemerr
    {\@latex@warning{Empty `thebibliography' environment}}%
   \endlist}

\def\JTeX{\leavevmode\lower .5ex\hbox{J}\kern-.17em\TeX}
\def\JLaTeX{\leavevmode\lower.5ex\hbox{J}\kern-.17em\LaTeX}
\makeatother
\makeatletter
\renewcommand{\section}{%
  \@startsection{section}%
   {1}%
   {\z@}%
   {-3.5ex \@plus -1ex \@minus -.2ex}%
   {2.3ex \@plus.2ex}%
   {\normalfont\normalsize\bfseries}%
}%

\renewcommand{\subsection}{%
  \@startsection{subsection}%
   {1}%
   {\z@}%
   {-3.5ex \@plus -1ex \@minus -.2ex}%
   {2.3ex \@plus.2ex}%
   {\normalfont\normalsize\bfseries}%
}%
\makeatother
\begin{document}

\title{Determinant formula for algebraic solutions of a 
$q$-analogue of the third Painlev\'e equation of type $D_7$}

\author{Teruhisa Tsuda%
\thanks{Department of Mathematical Sciences,
Aoyama Gakuin University,
Sagamihara, Kanagawa 252-5258, Japan.
E-mail: tudateru@math.aoyama.ac.jp}}
\date{December 24, 2026}
%\date{November 14, 2026}

\maketitle
\begin{abstract}
In this paper we study a $q$-analogue of the third
Painlev\'e equation of type $D_7$ using the
$\tau$-function formalism for the birational action
of the extended affine Weyl group $\widetilde W(A_4^{(1)})$.
The time evolution is induced by a half-translation,
and a quotient of its centralizer gives rise to
the $\widetilde W(A_1^{(1)})$-symmetry of the equation.
This symmetry generates a sequence of algebraic solutions
from a simple one.
We present a Casorati determinant formula for the associated $\tau$-functions, in which 
the matrix entries are given by a $q$-analogue of
Laguerre polynomials.
The key to the proof is to exploit two lowering
operators for these polynomials, 
thereby identifying
a Toda-type recurrence relation for the $\tau$-functions
with Jacobi's identity.
In the continuous limit, the Casorati determinants naturally
reduce to Wronski determinants of Laguerre polynomials,
yielding an explicit formula for algebraic solutions of the third Painlev\'e
equation of type $D_7$.
\end{abstract}

\renewcommand{\thefootnote}{\fnsymbol{footnote}}
\footnotetext{{\it 2020 Mathematics Subject Classification} 
%13F60, % Cluster algebras
14E07, % Birational automorphisms, Cremona group and generalizations 
20F55, % Reflection and Coxeter groups 
33E17, % Painleve-type functions
34M55, %painleve and other special equations; classification, hierarchies;
 39A13. %Difference equations, scaling (q-differences)
}
\footnotetext{{\it Keywords}: 
affine Weyl group, algebraic solution, Casorati determinant, $q$-Painlev\'e equation, tau-function}

\tableofcontents

\section{Introduction}

We consider the second-order 
$q$-difference equation, denoted by $q$-$P_{\rm III}(D_7)$,
\[
 f(qt)f(q^{-1}t)
 =\frac{(f(t)+t)(f(t)+at)}{f(t)+1}
\]
for an unknown function $f=f(t)$, where
$a,q\in{\mathbb C}^\times$ are parameters.
This equation was introduced by Nakazono and Nishioka
\cite{NN13} as a $q$-analogue of the third Painlev\'e 
equation of type $D_7$.
Indeed, the latter is recovered in the continuous limit;  see Sect.~\ref{subsec:continuous-limit}.
The third Painlev\'e equation is classified into
three types $P_{\rm III}(D_k)$ $(k=6,7,8)$ according to
the geometry of its space of initial conditions,
i.e. the type $D_k^{(1)}$ of the associated rational
surface \cite{OKSO06,STT02,S01}.

When $a=-1$, $q$-$P_{\rm III}(D_7)$
admits an algebraic solution $f(t)=-t^{2/3}$.
As pointed out in \cite{NN13},
successive applications of B\"acklund transformations
to this simple solution generate a sequence of algebraic
solutions with $a\in -q^{\mathbb Z}$. 

The aim of this paper is to present an explicit
determinant formula for these algebraic solutions.
We show that the associated $\tau$-functions
%are expressed as
can be expressed as
Casorati determinants whose entries are given by
a $q$-analogue of Laguerre polynomials.
The proof exploits 
two lowering operators for these polynomials
together with a general reduction formula for Casorati determinants,
thereby identifying a Toda-type recurrence relation
for the $\tau$-functions with Jacobi's identity
for a suitably chosen matrix.
In the continuous limit, these Casorati determinants 
naturally reduce
to Wronski determinants of Laguerre polynomials,
yielding an explicit formula for the {\it special polynomials}~\cite{OKSO06}
associated with the algebraic solutions of
$P_{\rm III}(D_7)$.
\medskip

In Sect.~\ref{sect:q-P3}, starting from
the birational representation of the extended affine Weyl group
$G=\widetilde W(A_4^{(1)})$ 
in terms of $\tau$-functions (Theorem~\ref{thm:A4_tau}),
we give a group-theoretical description of
$q$-$P_{\rm III}(D_7)$ and its B\"acklund transformations.
We determine the centralizer $C_G(S)$ of
a {\it half-translation} $S\in G$ that induces the time evolution
of $q$-$P_{\rm III}(D_7)$
and show that
the quotient group
$C_G(S)/\langle S\rangle\simeq\widetilde W(A_1^{(1)})$
gives rise to its B\"acklund transformations
(Theorem~\ref{thm:centralizer}, proved in the Appendix).
We also derive a bilinear formulation~(\ref{eq:bilinear})
of $q$-$P_{\rm III}(D_7)$.

In Sect.~\ref{sect:detformula}, 
we deduce from 
this bilinear formulation
a {\it Toda-type recurrence relation}~(\ref{eq:recursionforPhi}) that governs a sequence of
$\tau$-functions associated with the algebraic solutions
of $q$-$P_{\rm III}(D_7)$
(Proposition~\ref{prop:recursionforPhi}).
We then present the Casorati determinant formula
in terms of the $q$-analogue of Laguerre polynomials
(Theorem~\ref{thm:cas-det-formula}).
As a consequence, we show that the $\tau$-functions
are polynomials in $t^{1/3}$ with coefficients in
${\mathbb Z}[q^{1/3},q^{-1/3}]$ upon monic normalization
(Corollary~\ref{cor:polynomiality}).

In Sect.~\ref{sect:proof}, we first establish some basic
identities for Casorati determinants, including a general
reduction formula (Lemma~\ref{lemma:cas-reduction}),
and then prove Theorem~\ref{thm:cas-det-formula}.
The $q$-analogue of Laguerre polynomials
appearing in the matrix entries admits two distinct
lowering operators.
The key observation is 
that the two standard
{\it $q$-exponential functions} (\ref{eq:def-q-exp-1}) and (\ref{eq:def-q-exp-2}) lie in the kernels
of the respective lowering operators.
Finally, once the relevant Casorati determinants
are expressed as minors of a single matrix (Lemma~\ref{lemma:key}),
the Toda-type recurrence relation~(\ref{eq:recursionforPhi})
turns out to be an instance of Jacobi's identity.

Each of these sections 
concludes with a discussion
of the continuous limit from $q$-$P_{\rm III}(D_7)$
to $P_{\rm III}(D_7)$.
We explicitly compute the limits of the equation,
its bilinear formulation and B\"acklund transformations
(Sect.~\ref{subsec:continuous-limit}),
as well as those of the algebraic solutions and their
determinant formula
(Sect.~\ref{subsec:det-continuous-limit}).
Of particular interest is the continuous limit of
the proof itself (Sect.~\ref{subsec:limit-of-proof}).
The two $q$-exponential functions both tend to $e^z$,
while the two lowering operators coalesce into
a single second-order differential operator.
With this coalescence, a non-trivial determinant identity
(\ref{eq:wronski-exp-reductions-2}) emerges; it
enables us to give a direct proof of the  Wronski determinant formula
(Corollary~\ref{cor:classical-Wronski}).

\medskip
\noindent
\begin{note} \rm
Throughout this paper, we use the following notation from \(q\)-analysis. An empty product is understood to be $1$.
We write
\[
[n]_q=\frac{1-q^n}{1-q},\quad
[n]_q!=\prod_{j=1}^n[j]_q,\quad
[2n-1]_q!!=\prod_{j=1}^n[2j-1]_q
\]
for the {\it $q$-integer}, {\it $q$-factorial} and {\it $q$-double factorial}, respectively.
The {\it $q$-shifted factorials} are defined by 
\[
(a;q)_n=\prod_{j=0}^{n-1}(1-aq^j)
\quad(n\geq0),
\quad
(a;q)_\infty=\prod_{j=0}^\infty(1-aq^j),
\quad  
(a;p,q)_\infty=\prod_{i,j=0}^\infty(1-ap^iq^j),
\]
where $|p|,|q|<1$ are assumed for the infinite products.
We also use abbreviations such as 
$(a_1,\ldots,a_r;q)_\infty=\prod_{j=1}^r(a_j;q)_\infty$.
The {\it  theta function} is defined by
\[
\theta(a;q)=(a,q/a;q)_\infty
\]
and satisfies
\[
\theta(qa;q)=\theta(a^{-1};q)=-a^{-1}\theta(a;q).
\]
The {\it $q$-shift operator} and the {\it $q$-derivative}
are defined by
\[
\sigma_q:u(z)\mapsto u(qz),\quad
D_q:u(z)\mapsto\frac{u(z)-u(qz)}{(1-q)z},
\]
respectively.
Note that
\begin{equation} \label{eq:sigma&D}
 \sigma_q=1-(1-q)zD_q,
 \quad
 \sigma_q z=qz\sigma_q,
 \quad
 D_q\sigma_q=q\sigma_qD_q.
\end{equation}
We also use the notation $\sigma_{q,z}$ and $D_{q,z}$
to indicate the variable $z$ on which the operators act.
The two {\it $q$-exponential functions} are defined by
\begin{align} 
\label{eq:def-q-exp-1}
e_q(z)&=\frac{1}{((1-q)z;q)_\infty}
=\sum_{n=0}^\infty\frac{z^n}{[n]_q!},\\
\label{eq:def-q-exp-2}
E_q(z)&=(-(1-q)z;q)_\infty
=\sum_{n=0}^\infty q^{\binom{n}{2}}
\frac{z^n}{[n]_q!}
\end{align}
and satisfy
\begin{equation}
\label{eq:q-exp-id}
e_q(z)E_q(-z)=1,\quad
D_q e_q=e_q,\quad D_q E_q=\sigma_q E_q.
\end{equation}
Here the series representation of $e_q(z)$
is valid for $|(1-q)z|<1$.
As usual, 
when considering continuous limits of $q$-series,
we restrict $q$ to $0<q<1$ and let $q\to1$.
In particular, 
the convergence
\[
 \lim_{q\to1}e_q(z)=\lim_{q\to1}E_q(z)=e^z
\]
is locally uniform in $z \in {\mathbb C}$.
\end{note}

%%%%%%%
% Sect. 2  %
%%%%%%%
\section{A $q$-analogue of the third Painlev\'e equation of type $D_7$: $q$-$P_{\rm III}(D_7)$}
\label{sect:q-P3}

In this section we derive a $q$-analogue of the
third Painlev\'e equation of type $D_7$, 
denoted by $q$-$P_{\rm III}(D_7)$,
starting from the $\tau$-function formalism for the extended affine Weyl group 
$\widetilde W(A_4^{(1)})$ developed in \cite{T06a}.
The time evolution is
induced by an element $S$ of this group whose
square is a translation; cf. \cite{KNT11, NN13}.
The quotient of the centralizer of $S$ by $\langle S\rangle$ 
is isomorphic to $\widetilde W(A_1^{(1)})$
and acts on solutions 
by
B\"acklund transformations. 
The continuous limits of the equation, its B\"acklund
transformations and its bilinear formulation
are also presented.

\subsection{Birational representation of $\widetilde{W}(A_4^{(1)})$ in $\tau$-function formalism}
%\subsection{From  a birational representation of $\widetilde{W}(A_4^{(1)})$ to $q$-$P_{\rm V}$}

Consider the field $L=\mathbb{C}({\boldsymbol a})({\boldsymbol \tau})=
\mathbb{C}(a_0,a_1,\ldots, a_4)(\tau_1,\ldots,\tau_7)$ of rational functions. 
Define the birational transformations $s_i$ 
$(i \in {\mathbb Z}/5{\mathbb Z})$,
$\iota$ and $\pi$ by
\begin{equation} \label{eq:A4_tau}
\begin{aligned}
&s_0(\tau_1)=\frac{a_4}{{a_0}^2a_1a_2}\frac{a_2a_3\tau_1\tau_2\tau_6+a_0\tau_3\tau_4\tau_5+a_0a_3\tau_3\tau_6\tau_7}{\tau_4\tau_7},
\\
&s_0(\tau_4)=\frac{a_0a_4}{a_1a_2}\frac{a_2a_3\tau_1\tau_2\tau_6+a_0\tau_3\tau_4\tau_5+a_3\tau_3\tau_6\tau_7}{\tau_1\tau_7},
\\
&s_0(\tau_7)=\frac{a_4}{a_0a_1a_2}\frac{a_2a_3\tau_1\tau_2\tau_6+{a_0}^2\tau_3\tau_4\tau_5+a_0a_3\tau_3\tau_6\tau_7}{\tau_1\tau_4},
\\
&s_2(\tau_1)=\frac{a_0a_1}{{a_3}^2}\frac{a_0\tau_4\tau_5+a_2a_3\tau_6\tau_7}{\tau_3}, \quad
s_2(\tau_3)=\frac{a_0a_1}{a_2{a_3}^2}\frac{a_0\tau_4\tau_5+a_3\tau_6\tau_7}{\tau_1},
\\
&s_3(\tau_4)=\frac{a_2}{{a_0}^2a_3a_4}\frac{a_2a_3\tau_1\tau_2+a_0\tau_3\tau_7}{\tau_6}, 
\quad
s_3(\tau_6)=\frac{a_2a_3}{{a_0}^2a_4}\frac{a_2\tau_1\tau_2+a_0\tau_3\tau_7}{\tau_4},
\\
&s_1(\tau_{\{1,2\}})=\tau_{\{2,1\}}, \quad
s_4(\tau_{\{4,5\}})=\tau_{\{5,4\}}, \quad
\iota(\tau_{\{1,2,3,4,5,6,7\}})=\tau_{\{4,5,6,1,2,3,7\}},
\\
&\pi(\tau_1)=\frac{a_2a_3}{{a_0}^2a_4}\frac{a_2\tau_1\tau_2+a_0\tau_3\tau_7}{\tau_4}, \quad
\pi(\tau_{\{2,3,4,5,6,7\}})=\tau_{\{6,5,1,2,7,3\}}
\end{aligned}
\end{equation}
and
\begin{equation} \label{eq:A4_a}
s_i(a_j)=a_j {a_i}^{-C_{ij}}, \quad
\iota(a_i)=1/{a_{5-i}},  
\quad
\pi(a_i)=a_{i+2}  \quad(i, j \in\mathbb{Z}/5\mathbb{Z})
\end{equation}
where $(C_{ij})_{0 \leq i,j \leq 4}$ is the Cartan matrix 
of type $A_4^{(1)}$:
\[(C_{ij})_{0 \leq i,j \leq 4} =
\begin{pmatrix}
2&-1&&&-1\\
-1&2&-1&&\\
&-1&2&-1&\\
&&-1&2&-1\\
-1&&&-1&2
\end{pmatrix}
\qquad \qquad 
\begin{picture}(100,30)
\put(47,28){\small$0$} 
\put(50,21){\circle{4}} 

\put(30,5){\circle{4}}
\put(18,5){\small$1$} 
\put(70,5){\circle{4}} 
\put(76,5){\small$4$} 

\put(40,-15){\circle{4}}  
\put(34,-30){\small$2$} 
\put(42,-15){\line(1,0){16}}
\put(60,-15){\circle{4}}  
\put(60,-30){\small$3$} 

\put(39,-13){\line(-1,2){8}}
\put(61,-13){\line(1,2){8}}

%%%%

\put(48,20){\line(-5,-4){16.5}}
\put(52,20){\line(5,-4){16.5}}
\end{picture}
\]
In (\ref{eq:A4_tau}), we omit the action on each variable when it is trivial.
The action on ${\boldsymbol a}=(a_0,\ldots,a_4)$ is independent of $\boldsymbol\tau$.
%These parameters 
The parameters $a_i$ 
are called {\it multiplicative} root variables
and $Q=a_0a_1a_2a_3a_4$ corresponds to the null root of $A_4^{(1)}$. 
The generators $s_i$ and $\pi$ preserve $Q$ while $\iota(Q)=1/Q$.
The group $G=\langle s_0,\ldots,s_4,\iota,\pi \rangle$
acts on $L$ from the right,
in the sense that 
$(wv)(\varphi)=v(w(\varphi))$ for $w,v\in G$ and
$\varphi = \varphi({\boldsymbol a},{\boldsymbol \tau})\in L$.

\begin{thm}[see {\cite[Theorem~A.1]{T06a}}]
\label{thm:A4_tau}
The birational transformations {\rm(\ref{eq:A4_tau})} with {\rm(\ref{eq:A4_a})} 
realize the extended affine Weyl group
\[
G=\widetilde{W}(A_4^{(1)})=W(A_4^{(1)}) \rtimes \operatorname{Aut}(A_4^{(1)})
\]
over $L= {\mathbb C}({\boldsymbol a},{\boldsymbol \tau})$.
Here 
$W(A_4^{(1)})=\langle s_0, \ldots, s_4 \rangle $ 
is the affine Weyl group of type $A_4^{(1)}$
and 
$\operatorname{Aut}(A_4^{(1)})= \langle \pi, \iota\rangle$ 
is its diagram automorphism group,
which is isomorphic to the dihedral group of order $10$.
The fundamental relations are
\begin{align*}
&{s_i}^2={\rm id}, \quad s_i s_j = s_js_i \quad \text{if $C_{ij}=0$},
\quad s_i s_j s_i=s_j s_i s_j \quad  \text{if $C_{ij}=-1$},
\\
&\pi^5=\iota^2={\rm id}, \quad \iota\pi=\pi^{-1}\iota,  \quad
\pi s_i=s_{i-2}\pi,\quad
\iota s_i=s_{5-i}\iota.
\end{align*}
\end{thm}

Taking the variables
\begin{equation}  \label{eq:defof(f,g)}
(f,g)=\left( \frac{\tau_1\tau_2}{\tau_3\tau_7},\frac{\tau_4\tau_5}{\tau_6\tau_7}\right),
\end{equation}
one can obtain from (\ref{eq:A4_tau}) the birational realization of $\widetilde{W}(A_4^{(1)})$ over ${\mathbb C}({\boldsymbol a})(f, g)$.
Consider a translation
\[
T=\pi^2 s_1s_0s_4s_3,
\]
which acts on the multiplicative root variables as
\[T: (a_0,a_1,a_2,a_3,a_4)
\mapsto
\left(a_0,a_1,Q^{-1}a_2, Q a_3,a_4\right).
\]
Since $a_0$, $a_1$, $a_4$ and $a_2a_3$
are invariant under $T$, we take 
$t=a_3$
as the independent variable so that 
$T(t)=Q t$.
Regarding $f=f(t)$ and $g=g(t)$ as unknown functions of $t$,
the action of $T$ yields 
the $q$-Painlev\'e V equation ($q$-$P_{\rm V}$) \cite{RGO01}:
 \begin{equation*}
\begin{aligned}
{\underline f} f
&= \left(\frac{a_0}{a_2a_3} \right)^2
\frac{
\left(g+\dfrac{t}{a_0} \right)
\left(g+ \dfrac{t}{a_0a_1} \right)
}{
g+\dfrac{a_2a_3}{a_0}
},\\
{\bar g} g
&=
\left(\frac{a_2a_3}{a_0} \right)^2
\frac{
\left(f+ \dfrac{a_0 t}{a_2a_3} \right) \left(f+\dfrac{a_0a_4t}{a_2a_3}\right)
}{
f+\dfrac{a_0}{a_2a_3}
},
\end{aligned}
\end{equation*}
where the symbols $\underline f$ and $\bar g$ 
stand for $f (Q^{-1} t)$ and $g(Q t)$, respectively.

\subsection{$q$-$P_{\rm III}(D_7)$ and its B\"acklund symmetries}
 \label{subsec:qp3d7}

Consider an element
\begin{equation}\label{eq:S}
S= \pi s_4s_3 
\end{equation}
which satisfies $S^2=T$ and acts on the root variables as 
\[
 S:(a_0,a_1,a_2,a_3,a_4)\longmapsto
 \left(a_2a_3,a_4,\frac{1}{a_3a_4},a_0a_3a_4, a_1\right).
\]

\begin{thm}  \label{thm:centralizer}
Let $G=\widetilde{W}(A_4^{(1)})$ and $S= \pi s_4s_3$. 
Then the centralizer of 
$S$ has the presentation 
\begin{align*}
C_G(S)&=\{w\in G\mid wS=Sw\} \\
&=\left\langle r,\rho\ \middle|\
r^2=1,\ r\rho^2=\rho^2r
\right\rangle, 
\end{align*}
where $r=s_1s_4$ and 
$\rho= \pi^3 s_3$ 
so that $\rho^2=S$.
Furthermore, the quotient group
has the presentation
\[
C_G(S)/\langle S\rangle
=
\left\langle  [r],[\rho] \ \middle| \
 [r]^2=[\rho]^2=1
\right\rangle 
\]
and is isomorphic to $\widetilde W(A_1^{(1)})$
with $[r]$ and $[\rho]$ as
a simple reflection and the diagram automorphism,
respectively.
Here $[w]$ denotes the class of $w\in C_G(S)$
modulo $\langle S\rangle$.
\end{thm}

A proof is given in Appendix A.
This theorem provides an example of a
group-theoretic interpretation of 
{\it projective reduction} \cite{KNT11}.
It suggests the existence of a $q$-Painlev\'e equation
with $S$ as its time evolution and
$\widetilde W(A_1^{(1)})$ as its group of
B\"acklund symmetries.
Such an equation is derived as follows.

The action of $S$ interchanges the four $T$-invariant quantities
as $a_0 \leftrightarrow a_2a_3$ and  $a_1\leftrightarrow  a_4$.
Hence we restrict the root variables to the locus
\begin{equation} \label{eq:calA}
{\cal A}=
\left\{
\mathbf a\in(\mathbb C^\times)^5
\ \middle|\
a_0=a_2a_3,\ a_1=a_4
\right\},
\end{equation}
which is invariant under $S$.
Taking $q=a_0a_1$, so that $q^2=Q$, 
we parametrize ${\cal A}$ by $(q,a,t) \in(\mathbb C^\times)^3$ as
\[
(a_0,a_1,a_2,a_3,a_4)
=\left( \frac{q}{a}, a, \frac{q}{at}, t,a\right).
\]
Under the restriction to ${\cal A}$,
the action of $S$ is given by 
\[
S:(q,a,t)\mapsto(q,a,q t)
\]
and
\[
S(f)=\frac{(f+t)(f+at)}{g(f+1)},\quad
S(g)=f.
\]
Regarding $f=f(t)$ and $g=g(t)$ as functions of $t$,
we have $g(qt)=f(t)$.
Eliminating $g$,
we obtain the second-order $q$-difference equation
\begin{equation}  \label{eq:q-P}
f(qt)f(q^{-1}t)
=
\frac{(f(t)+t)(f(t)+a t)}
{f(t)+1}
\end{equation}
with $a \in {\mathbb C}^\times$ being a constant parameter.
This is a $q$-analogue of the third Painlev\'e  equation of type $D_7$,
originally introduced in \cite{NN13}.
We denote (\ref{eq:q-P}) by $q$-$P_{\rm III}(D_7)$.

Next we consider the B\"acklund symmetries of
$q$-$P_{\rm III}(D_7)$.
The generators
$r=s_1s_4$ and $\rho=\pi^3 s_3$ of $C_G(S)$ preserve ${\cal A}$
and act on its coordinates as
\[
r:(q,a,t)\mapsto(q,1/a,at),\quad
\rho:(q,a,t)\mapsto(q,q/a,at);
\]
in particular, $q$ is invariant under $C_G(S)$.
For a solution $f(t)$ of $q$-$P_{\rm III}(D_7)$ 
with parameter $a$ and an element
$w\in C_G(S)$, we define the transform $f_w$ by
\[
f_w(w(t))=w(f)(t).
\]
Since $w$ commutes with $S$, the function $f_w(t)$
is a solution with parameter $w(a)$.
It follows from $S(t)=qt$ and $S(f)(t)=f(qt)$
that $f_S=f$.
Consequently, both $f_w$ and $w(a)$ depend only on the class $[w]$;
thus the quotient group $C_G(S)/\langle S\rangle$
acts on the solutions of $q$-$P_{\rm III}(D_7)$
by B\"acklund transformations.
Writing $f_{[w]}$ for $f_w$, we have
\begin{subequations}
\label{subeq:BtrofqP3}
\begin{align}
[r]:& \quad a \mapsto 1/a,  \quad
f_{[r]}(t) =
f(t/a),
\\
[\rho]: & \quad a
\mapsto q/a,  \quad 
f_{[\rho]}(t)
=
\frac{t}{f (t/a)}
\left(
1+\frac{q}{a} \cdot
\frac{f (t/a)+t}{f( qt/a)}
\right).
\end{align}
\end{subequations}

Let
\[
r_0=[r],\quad r_1=[\rho]^{-1}[r][\rho]
\]
be the simple reflections of $C_G(S)/\langle S\rangle \simeq \widetilde W(A_1^{(1)})$.
The multiplicative root variables $b_0$ and $b_1$ of $A_1^{(1)}$
can be chosen as
\[
b_0=a,\quad b_1=q/a
\]
and $b_0b_1=q$ corresponds to the null root.
The generators then act as
\[ r_i(b_j)=b_j {b_i}^{-C_{ij}'}, \quad [\rho](b_i)=b_{1-i} \quad (i,j=0,1)
\]
where 
$(C_{ij}')_{0 \leq i,j \leq 1}$ is the Cartan matrix of type $A_1^{(1)}$:
\[
(C_{ij}')_{0 \leq i,j \leq 1}=\begin{pmatrix}2 &-2 \\ -2 &2\end{pmatrix}
\qquad \qquad
\begin{picture}(40,20)
\put(10,5){\circle{4}}
\put(4,-10){$0$}
\put(30,5){\circle{4}}
\put(30,-10){$1$}
\put(12,6){\line(1,0){16}}
\put(12,4){\line(1,0){16}}
\end{picture}
\]

Note that the involution $\iota$ ($\notin C_G(S)$) also preserves
${\cal A}$ and reverses the time evolution, i.e.,
$\iota S\iota=S^{-1}$.
If we define the transform $f_\iota$ by
\[
f_\iota(\iota(t))=\iota(f)(t)
\]
then we obtain the B\"acklund transformation
\begin{equation} \label{eq:BtrofqP3_iota}
\iota:\quad
q\mapsto q^{-1},\quad a\mapsto a^{-1},\quad
f_\iota(t)=f(t/a).
\end{equation}

\subsection{$\tau$-Functions and bilinear equations for $q$-$P_{\rm III}(D_7)$}
\label{subsec:bilinear}

In the birational representation (\ref{eq:A4_tau}) of
$G=\widetilde W(A_4^{(1)})$,
we restrict the parameter space to ${\cal A}$ (see (\ref{eq:calA}))
and consider the variables 
$\tau_i$ $(1\leq i\leq 7)$
as functions of $t$ such that
\[
S(\tau_i)(t)=\tau_i(qt).
\]
Under the restriction to ${\cal A}$, 
the action of 
 $S=\pi s_4 s_3$ reads
\begin{equation}
\label{eq:S_tau}
\begin{aligned}
&S:(q,a,t)\mapsto(q,a,qt),\\
&S(\tau_1)=
\frac{\tau_1\tau_2+at\tau_3\tau_7}{t\tau_5},
\quad
S(\tau_2)=
\frac{\tau_1\tau_2+t\tau_3\tau_7}{at\tau_4},
\quad
S(\tau_3)=
\frac{\tau_1\tau_2+\tau_3\tau_7}{at^2\tau_6},\\
&S(\tau_4)=\tau_1,\quad S(\tau_5)=\tau_2,
\quad
S(\tau_6)=\tau_7,\quad S(\tau_7)=\tau_3.
\end{aligned}
\end{equation}
From the last four relations in (\ref{eq:S_tau}),
we can express the seven {\it $\tau$-functions} 
in terms of the triple $(\xi,\eta,\zeta)=(\tau_1, \tau_2, \tau_7)$
as follows:
\[
\begin{aligned}
\tau_4&=\xi(t/q), & \tau_1&=\xi(t),    \\
\tau_5&=\eta(t/q),  & \tau_2&=\eta(t),  \\
\tau_6&=\zeta(t/q),  & \tau_7&=\zeta(t), & \tau_3&=\zeta(qt).
\end{aligned}
\]
The remaining three relations in (\ref{eq:S_tau})
yield the bilinear equations for $(\xi,\eta,\zeta)$:
\begin{equation}\label{eq:bilinear}
\begin{aligned}
t\xi(qt)\eta(t/q)
&=\xi(t)\eta(t)+at\zeta(qt)\zeta(t),\\
at\eta(qt)\xi(t/q)
&=\xi(t)\eta(t)+t\zeta(qt)\zeta(t),\\
at^2\zeta(q^2t)\zeta(t/q)
&=\xi(t)\eta(t)+\zeta(qt)\zeta(t).
\end{aligned}
\end{equation}
Via the relation (cf. (\ref{eq:defof(f,g)}))
\begin{equation}
\label{eq:f_tau}
f(t)=\frac{\xi(t)\eta(t)}{\zeta(qt)\zeta(t)},
\end{equation}
this system provides a 
bilinear formulation of $q$-$P_{\rm III}(D_7)$.
Indeed, multiplying the first two equations in
(\ref{eq:bilinear}) and dividing by the third and by $\zeta(qt)\zeta(t)$,
one can recover $q$-$P_{\rm III}(D_7)$.

As in Sect.~\ref{subsec:qp3d7}, the quotient group
$C_G(S)/\langle S\rangle \simeq \widetilde W(A_1^{(1)})$
acts on the solutions $(\xi,\eta,\zeta)$
of  (\ref{eq:bilinear})
%of the bilinear equations (\ref{eq:bilinear})
by B\"acklund transformations.
For $w\in C_G(S)$, 
the transforms
are defined by
\[
\varphi_{[w]}(w(t))=w(\varphi)(t), \quad \text{where}  \quad
\varphi=\xi,\eta,\zeta.
\]
The action of 
the generators reads
%\begin{subequations}
%\label{subeq:BtrofqP3_tau}
\begin{align*}
[r] :& \quad a \mapsto 1/a,  \quad
\xi_{[r]}(t)=\eta(t/a), \quad
\eta_{[r]}(t)=\xi(t/a), \quad
\zeta_{[r]}(t)=\zeta(t/a),
\\
[\rho] : & \quad a
\mapsto q/a,  \quad
\xi_{[\rho]}(t)=
\frac{t}{\xi(t/a)}
\left(
\zeta(t/a)\eta(qt/a)
+\frac{qt}{a^2}\zeta(q^2t/a)\eta(t/(qa))
\right),
\nonumber
\\
& \quad
\eta_{[\rho]}(t)=\zeta(qt/a), \quad
\zeta_{[\rho]}(t)=\eta(t/a).
\end{align*}
%\end{subequations}
For $\iota$ ($\notin C_G(S)$), if we define
the transform $\varphi_\iota$ by
\[
\varphi_\iota(\iota(t))=\iota(\varphi)(t),
\quad \text{where}  \quad
\varphi=\xi,\eta,\zeta,
\]
then we obtain 
the B\"acklund transformation
\begin{align*}
\iota:\quad
&q\mapsto q^{-1},\quad a\mapsto a^{-1},\\
&\xi_\iota(t)=\xi(t/a),\quad
\eta_\iota(t)=\eta(t/a),\quad
\zeta_\iota(t)=\zeta(qt/a).
\end{align*}

%\subsection{Continuous limit}
\subsection{Continuous limit to $P_{\rm III}(D_7)$}
\label{subsec:continuous-limit}

First we consider the continuous limit of
$q$-$P_{\rm III}(D_7)$ and its B\"acklund transformations;
cf. Sect.~\ref{subsec:qp3d7}.
We rewrite (\ref{eq:q-P}) as
\[
\frac{f(qt)f(q^{-1}t)}{f(t)^2}
=\frac{1}{1+f(t)} \left(
1+
\frac{(1+a) t}{f(t)}+ \frac{a t^2}{f(t)^2}
\right)
\]
and make the substitutions
\begin{equation}\label{eq:continuous-scaling}
  q=e^{\varepsilon}, \quad
  a=-e^{\alpha\varepsilon}, \quad
  t=\varepsilon^{3} x,
 \quad
  f=\varepsilon^2y.
\end{equation}
Therefore $y=y(x)$ satisfies 
\[
\frac{y(e^\varepsilon x)y(e^{-\varepsilon}x)}{y^2}
=
\frac{1}{1+\varepsilon^2y}
%(1+\varepsilon^2y)^{-1}
\left(
1+\varepsilon(1-e^{\alpha\varepsilon})
\frac{x}{y}
-\varepsilon^2e^{\alpha\varepsilon}
\frac{x^2}{y^2}
\right).
\]
Expanding both sides in $\varepsilon$, we obtain
\begin{align*}
\mathrm{LHS}
&=1+\varepsilon^2\vartheta_x^2\log y
+O(\varepsilon^4),
\\
\mathrm{RHS}
&=1+\varepsilon^2
\left(
-y-\frac{\alpha x}{y}-\frac{x^2}{y^2}
\right)+O(\varepsilon^3),
\end{align*}
where 
\[
\vartheta_x=x \dfrac{d}{dx}
\]
denotes the Euler operator.
Comparing the coefficients of $\varepsilon^2$,
we find that the continuous limit of
(\ref{eq:q-P}) as $\varepsilon\to0$
is the second-order ordinary
differential equation for $y=y(x)$:
\begin{equation}
\label{eq:P3-log}
\vartheta_x^2\log y
=-y-\frac{\alpha x}{y}-\frac{x^2}{y^2},
\end{equation}
equivalently,
 the Painlev\'e III equation of type $D_7$ (see \cite{OKSO06}):
\begin{equation}  \label{eq:p3d7}
\frac{d^2y}{dx^2}
=
\frac{1}{y}\left(\frac{dy}{dx}\right)^2
-\frac{1}{x}\frac{dy}{dx}
-\frac{y^2}{x^2}
-\frac{\alpha}{x}
-\frac{1}{y}.
\end{equation}
The B\"acklund transformations of $q$-$P_{\rm III}(D_7)$, 
$[r]$ and $[\rho]$ in (\ref{subeq:BtrofqP3}),
also admit a continuous limit $\varepsilon \to 0$ under the substitutions
(\ref{eq:continuous-scaling}).
The limiting
transformations are given by
%\begin{subequations}\label{subeq:BtrofP3}
\begin{align*}
[r]: &\quad
\alpha\mapsto-\alpha,\quad
y_{[r]}(x)=y(-x),\\
[\rho]: &\quad
\alpha\mapsto 1-\alpha,\quad
y_{[\rho]}(x)=
\frac{x}{y(-x)^2}
\left(
(\alpha-1)y(-x)-xy'(-x)-x
\right).
\end{align*}
%\end{subequations}
These two transformations generate a group of
B\"acklund symmetries of (\ref{eq:p3d7})
isomorphic to $\widetilde W(A_1^{(1)})$,
while the involution $\iota$ in (\ref{eq:BtrofqP3_iota})
reduces to the identity
in the continuous limit.

Next we consider the continuous limit of
the bilinear equations (\ref{eq:bilinear}) of $q$-$P_{\rm III}(D_7)$;
cf. Sect.~\ref{subsec:bilinear}.
To take the limit $\varepsilon \to 0$ under the substitutions
(\ref{eq:continuous-scaling}),
we normalize the $\tau$-functions as
\[
\xi(t)=\varepsilon J(t)K(t)\Xi(x),\quad
\eta(t)=\varepsilon\frac{K(qt)}{J(t)}{\mathrm H}(x),\quad
\zeta(t)=K(t){\mathrm Z}(x);
\]
thus we have
\[
y(x)=\frac{\Xi(x){\mathrm H}(x)}{{\mathrm Z}(q x){\mathrm Z}(x)}
\]
by (\ref{eq:f_tau}).
Here $J(t)$ and $K(t)$ are normalization factors
chosen to satisfy
\begin{equation}\label{eq:normalization-condition}
tJ(qt)=J(t/q),\quad
at^2K(q^2t)K(t/q)=K(qt)K(t)
\end{equation}
so that
the bilinear equations (\ref{eq:bilinear})
take the form
\begin{equation}
\label{eq:P3-bilinear}
\begin{aligned}
\Xi(qx){\mathrm H}(x/q)
-\Xi(x){\mathrm H}(x)&=
-\varepsilon e^{\alpha\varepsilon}x
{\mathrm Z}(qx){\mathrm Z}(x),
\\
{\mathrm H}(qx)\Xi(x/q)
-\Xi(x){\mathrm H}(x)
&=
\varepsilon x{\mathrm Z}(qx){\mathrm Z}(x),
\\
{\mathrm Z}(q^2x){\mathrm Z}(x/q)
-{\mathrm Z}(qx){\mathrm Z}(x)
&=
\varepsilon^2\Xi(x){\mathrm H}(x).
\end{aligned}
\end{equation}

Recall that,
for a pair of functions $F(x)$ and $G(x)$,
the {\it Hirota derivatives}
${{\cal D}_x}^k \, F(x)\cdot G(x)$ $(k=0,1,\ldots)$
associated with the Euler operator
$\vartheta_x=x\,d/dx$ 
are defined 
by the generating function
\[
e^{\varepsilon{\cal D}_x}F(x)\cdot G(x)
=F(qx)G(x/q),
\quad\text{where}\quad q=e^\varepsilon.
\]
It follows from the definition that
${{\cal D}_x}^k \, F \cdot G =(-1)^k{{\cal D}_x}^k \, G \cdot F$
and,
in particular,  that 
${{\cal D}_x}^k \, F \cdot F  =0$
 for odd $k$.
For later use, we also note the identity
\begin{equation}\label{eq:Hirota-identity}
{\vartheta_x}^2\log(FG)
=\frac{{{\cal D}_x}^2 \, F\cdot G}{FG}
-\left(\frac{{\cal D}_x \, F\cdot G}{FG}\right)^2.
\end{equation}

Taking the sum of the first two equations in
(\ref{eq:P3-bilinear})
 yields
\begin{equation}
(e^{\varepsilon{\cal D}_x}+e^{-\varepsilon{\cal D}_x}-2)
\Xi(x)\cdot{\mathrm H}(x)
=\varepsilon(1-e^{\alpha\varepsilon})
x{\mathrm Z}(qx){\mathrm Z}(x)=O(\varepsilon^2).
\end{equation}
From the second and third equations,
we have
 \begin{align*}
&(e^{\varepsilon{\cal D}_x}-1)
{\mathrm H}(x)\cdot\Xi(x)
=\varepsilon x{\mathrm Z}(qx){\mathrm Z}(x)
=O(\varepsilon),
\\
&\left(e^{\frac{3}{2}\varepsilon{\cal D}_x}-e^{\frac{1}{2}\varepsilon{\cal D}_x}
\right)
{\mathrm Z}(q^{1/2}x)\cdot{\mathrm Z}(q^{1/2}x)
=\varepsilon^2
\Xi(x){\mathrm H}(x)
=O(\varepsilon^2),
\end{align*}
respectively.
Comparing the leading terms in $\varepsilon$,
we obtain the bilinear differential equations
in the limit $\varepsilon\to 0$:
\begin{equation}\label{eq:bilinear-P3}
\begin{aligned}
{{\cal D}_x}^2 \,
\Xi\cdot{\mathrm H}
&=-\alpha x{\mathrm Z}^2,
\\
{\cal D}_x \, 
\Xi\cdot{\mathrm H}
&=-x{\mathrm Z}^2,
\\
{{\cal D}_x}^2 \,
{\mathrm Z}\cdot{\mathrm Z}
&=\Xi{\mathrm H}.
\end{aligned}
\end{equation}
Via the relation
\[
y=\frac{\Xi{\mathrm H}}{{\mathrm Z}^2},
%=2\vartheta_x^2\log{\mathrm Z},
\]
%the second equality following from the third equation in (\ref{eq:bilinear-P3}),
this system provides a bilinear formulation of
$P_{\rm III}(D_7)$. 
Indeed, using the identity (\ref{eq:Hirota-identity}),
we deduce from (\ref{eq:bilinear-P3}) that
\begin{align*}
{\vartheta_x}^2\log y
&=
\frac{{{\cal D}_x}^2 \,
\Xi\cdot{\mathrm H}}{\Xi{\mathrm H}}
-\left(
\frac{{{\cal D}_x} \,
\Xi\cdot{\mathrm H}}{\Xi{\mathrm H}}
\right)^2
-\frac{{{\cal D}_x}^2 \,
{\mathrm Z}\cdot{\mathrm Z}}{{\mathrm Z}^2}\\
&=-\frac{\alpha x}{y}-\frac{x^2}{y^2}-y,
\end{align*}
%recovering (\ref{eq:P3-log}).
which is exactly  (\ref{eq:P3-log}).

%%%%%%%
% Sect. 3  %
%%%%%%%
\section{Algebraic solutions of $q$-$P_{\rm III}(D_7)$ and their
determinant formula}
\label{sect:detformula}

In this section we construct a sequence of $\tau$-functions
for the algebraic solutions of $q$-$P_{\rm III}(D_7)$
by means of a Toda-type equation associated with
a translation in $\widetilde W(A_1^{(1)})$.
After a suitable normalization, 
we establish a determinant formula for these
$\tau$-functions,
in which the matrix entries are given by
a $q$-analogue of Laguerre polynomials.
The determinantal structure of the algebraic solutions
is preserved under the continuous limit from
$q$-$P_{\rm III}(D_7)$ to $P_{\rm III}(D_7)$,
with Casorati determinants naturally converging to
Wronski determinants.

\subsection{Algebraic solutions and the Toda equation}
It is readily verified 
that $q$-$P_{\rm III}(D_7)$:
\[
f(qt)f(q^{-1}t)
=
\frac{(f(t)+t)(f(t)+a t)}
{f(t)+1}
\]
admits an algebraic solution
\begin{equation} \label{eq:seed}
f=-t^{2/3}
\end{equation}
when $a=-1$.
Furthermore, as pointed out in \cite{NN13},
successive applications of
B\"acklund transformations generate 
a sequence of algebraic solutions with parameter
$a \in -q^{\mathbb Z}$ from this simple solution (\ref{eq:seed}).
An effective way to construct this sequence is to employ
the B\"acklund transformations in the $\tau$-function formalism;
see Sect.~\ref{subsec:bilinear}.

Let $(\xi,\eta,\zeta)$ be a solution of 
the bilinear equations
(\ref{eq:bilinear}) with parameter $a$.
Recall that
$\widetilde W(A_1^{(1)})$ acts on the quadruple
$(a; \xi,\eta,\zeta)$
by B\"acklund transformations.
Consider the translation
\[
U=[\rho][r]\in\widetilde W(A_1^{(1)})
\]
whose action reads
\begin{align*}
U:\quad
&a\mapsto qa,\\
&\xi_U(t)=\frac{t}{\eta(t)}
\left(
\zeta(t)\xi(qt)
+qa^2t\zeta(q^2t)\xi(t/q)
\right),\\
&\eta_U(t)=\zeta(qt),\quad
\zeta_U(t)=\xi(t).
\end{align*}
The last two relations allow us to describe
the $U$-orbit of $(a; \xi,\eta,\zeta)$
in terms of a single sequence of $\tau$-functions
$\{\Theta_n(t)\mid n\in\mathbb Z\}$ 
defined by
\[
\Theta_n(t)=\xi_{U^n}(t);
\]
that is,
\[
U^n:\quad
(a;\xi(t),\eta(t),\zeta(t))
\mapsto
(q^na;\Theta_{n}(t),\Theta_{n-2}(qt),\Theta_{n-1}(t)).
\]
The $\tau$-sequence $\{\Theta_n(t)\mid n\in\mathbb Z\}$ 
is governed by the Toda-type equation
\begin{equation}\label{eq:Toda}
\Theta_{n+1}(t)\Theta_{n-1}(qt)
=aq^{n+1}t^2\Theta_n(q^2t)\Theta_n(t/q)
-\Theta_n(qt)\Theta_n(t),
\end{equation}
which
is immediate from the third equation in
(\ref{eq:bilinear}).
By (\ref{eq:f_tau}),  
the corresponding solution
of $q$-$P_{\rm III}(D_7)$ with parameter $q^na$
is expressed
as
\begin{equation}\label{eq:f-tau-sequence}
f(t)
=
\frac{\Theta_{n}(t)\Theta_{n-2}(qt)}
{\Theta_{n-1}(qt)\Theta_{n-1}(t)}.
\end{equation}

We now return to the algebraic solution
(\ref{eq:seed}) of $q$-$P_{\rm III}(D_7)$ with parameter $a=-1$.
To construct the corresponding $\tau$-sequence 
$\{\Theta_n(t)\mid n\in\mathbb Z\}$
using
 (\ref{eq:Toda}),
we shall first specify the initial functions
$\Theta_0(t)=\xi(t)$ and $\Theta_{-1}(t)=\zeta(t)$.
Put $a=-1$ and $f=-t^{2/3}$.
Eliminating $\eta$ from the first and third equations
in (\ref{eq:bilinear}) by means of (\ref{eq:f_tau}),
we obtain
\begin{align} 
\label{eq:eqforinitial-1}
\frac{\xi(qt)\zeta(t/q)}
{\xi(t/q)\zeta(qt)}
&=\frac{q^{2/3}(1+t^{1/3})}{t},
\\
\label{eq:eqforinitial-2}
\frac{\zeta(q^2t)\zeta(t/q)}
{\zeta(qt)\zeta(t)}
&=\frac{t^{2/3}-1}{t^2}.
\end{align}
The second equation in (\ref{eq:bilinear})
is then automatically satisfied since $f=-t^{2/3}$
solves $q$-$P_{\rm III}(D_7)$.
These equations are regarded as first-order difference
equations for the ratios $\xi(t)/\zeta(t)$ and $\zeta(qt)/\zeta(t)$.
Hereafter, we set
\[
q=h^3
\]
and assume $|h|<1$.
Up to a $q^2$-periodic factor, the solutions of (\ref{eq:eqforinitial-1}) and  (\ref{eq:eqforinitial-2}) are given by
\[
\frac{\xi(t)}{\zeta(t)}
=\frac{\theta(-h t^{1/3};h^2)^3}{(-h t^{1/3};h^2)_\infty}
t^{1/3}
\quad \text{and} \quad
\frac{\zeta(qt)}{\zeta(t)}
=\frac{\theta(h^2 t^{2/3};h^4)^3}{(h^2 t^{2/3};h^4)_\infty},
\]
respectively.
Consequently, 
we may take the initial $\tau$-functions as
\begin{align*}
\Theta_{-1}(t)=\zeta(t)
&=\frac{ {(h^4t^{-2/3};h^2,h^4)_\infty}^3}
{{(h^2t^{2/3};h^2,h^4)_\infty}^2},\\
\Theta_0(t)=\xi(t)
&= 
\frac{\theta(-h  t^{1/3};h^2)^3}{(-h t^{1/3};h^2)_\infty}
t^{1/3}
\Theta_{-1}(t).
\end{align*}
Starting from these initial functions,
we can recursively generate the $\tau$-sequence
associated with the algebraic solutions
of $q$-$P_{\rm III}(D_7)$
by applying the Toda-type equation (\ref{eq:Toda}).

\subsection{Determinant formula}

%We establish a determinant formula for the $\tau$-sequence constructed in the preceding subsection.
For each $n\in\mathbb Z$, 
introducing the normalization factor 
\begin{align}
{\cal N}_n(t)
&=
(-1)^{n(n+1)/2}
h^{n(n+1)(2n+1)/6}
t^{(n+1)(n+2)/6}
\,
\frac{
{(h^2t^{-1/3},-h^{1-n}t^{-1/3};h,h^2)_\infty}^3
}{
{(ht^{1/3},-h^{n+2}t^{1/3};h,h^2)_\infty}^2
}
\nonumber
\\
& \quad
\times
\frac{{(h;h^2)_\infty}^n
(h^{2n+3};h^2,h^2)_\infty}
{(h^3;h^2,h^2)_\infty},
\label{eq:defofN}
\end{align}
we define the function $\Phi_n=\Phi_n(z;h)$ by
\begin{equation}\label{eq:normalized-tau}
\Theta_n(t)={\cal N}_n(t)\Phi_n(z;h)
\end{equation}
with
\[
q t=(1-h)^3z^3.
\]
In what follows, we suppress the dependence on the base $h$ whenever no confusion can arise.

\begin{prop}\label{prop:recursionforPhi}
The functions $\Phi_n(z)$ $(n \in {\mathbb Z})$ 
are
determined from the initial conditions 
$\Phi_{-1}(z)=\Phi_0(z)=1$
by the recurrence relation
\begin{align}
\nonumber
&h^{n}(1-h)^2[2n+1]_h z
\Phi_{n+1}(z)\Phi_{n-1}(hz)\\
&\quad
=h \Phi_n(z)\Phi_n(hz) 
-
\left(h-(1-h)z\right)
\left(1+h^n(1-h)z\right)
\Phi_n(h^2z)\Phi_n(z/h).
\label{eq:recursionforPhi}
\end{align}
\end{prop}

\pf
A straightforward calculation shows that
${\cal N}_{-1}(t)=\Theta_{-1}(t)$ and
${\cal N}_0(t)=\Theta_0(t)$, and that
\begin{align*}
\frac{{\cal N}_{n+1}(t){\cal N}_{n-1}(qt)}
{{\cal N}_n(qt){\cal N}_n(t)}
&=-h^n(1-h^{2n+1})t^{1/3},\\
q^{n+1}t^2
\frac{{\cal N}_n(q^2t){\cal N}_n(t/q)}
{{\cal N}_n(qt){\cal N}_n(t)}
&=(t^{1/3}-1)(1+h^{n+1}t^{1/3}).
\end{align*}
Hence,
the substitution (\ref{eq:normalized-tau}) yields
the initial conditions and transforms
the Toda-type equation (\ref{eq:Toda}) with $a=-1$ into 
the recurrence relation (\ref{eq:recursionforPhi}).
\qed
\\

Proposition~\ref{prop:recursionforPhi} implies that
$\Phi_n(z;h)$ is a rational function of $z$.
However, 
we observe in the following examples
that it is a polynomial in $z$:
\begin{align*}
\Phi_{-2}&=-z,\quad
\Phi_{-1}=\Phi_0=1,\quad
\Phi_1=z+1,\\
\Phi_2&=\frac{z}{[3]_h}
\left(
hz^2+\frac{[4]_h}{h}z+\frac{[5]_h}{h^2}
\right),\\
\Phi_3&=\frac{z^2}{{[3]_h}^2}
\left(
\frac{h^4}{[5]_h}z^4+(1+h^2)z^3
+\frac{(1+h^3)[4]_h}{h^3}z^2
+\frac{(1+h^2)[7]_h}{h^5}z
+\frac{[7]_h}{h^5}
\right),
\\
\Phi_4&=\frac{z^4}{{[3]_h}^3}
\left(
\frac{h^{10}}{{[5]_h}^2[7]_h}z^6
+\frac{h^4(1+h^2)(1+h^3)}{[5]_h[7]_h}z^5
+\frac{1-h+h^2}{h}z^4
\right.\\
&\qquad\qquad\quad
+\frac{[3]_h(1+h^2)(1+h^3)(1+h^4)}
{h^5[5]_h}z^3
+\frac{[11]_h+h^4+h^6}{h^8}z^2\\
&\qquad\qquad\quad
 \left.
+\frac{(1+h^2)(1+h^3)}{h^{10}[5]_h}
\bigl([11]_h+h[2]_h[3]_h(1+h^5)\bigr)z
+\frac{[11]_h}{h^{11}}
\right).
\end{align*}
We shall show below, by establishing a determinant
formula, that this is indeed the case for all $n \in {\mathbb Z}$;
see Theorem~\ref{thm:cas-det-formula}
and Corollary~\ref{cor:polynomiality}.
It suffices to consider the case $n \geq 1$ by virtue of the identity
\begin{equation}\label{eq:reflectionforPhi}
\Phi_{-n-1}(z;h)=
\frac{h^{3\binom{n+1}{3}}(-z)^n}
{[2n-1]_h !!}
\Phi_{n-1}(-h^{-n}z;h)
\quad (n\geq1)
\end{equation}
which can be
verified from the recurrence relation~(\ref{eq:recursionforPhi})
and initial conditions.

Let $p_k^{(\beta)}(z;h)$ $(k \in {\mathbb Z})$ be polynomials in $z$ defined as follows:
\begin{equation}\label{eq:qLaguerre}
p_k^{(\beta)}(z;h)=
\begin{cases}
\displaystyle
\sum_{j=0}^k
\frac{(h^{-2\beta};h^{-2})_{k-j}}
{(h^{-3};h^{-3})_{k-j}}
\frac{z^j}{[j]_h!}
& (k\geq0) \\
0 & (k<0).
\end{cases}
\end{equation}
Their generating function is given by
\begin{equation}\label{eq:generating-function}
G_h^{(\beta)}(z,w)
=\sum_{k=0}^{\infty}p_k^{(\beta)}(z;h)
w^k
=e_h(zw)\sum_{k=0}^{\infty}
\frac{(h^{-2\beta};h^{-2})_k}
{(h^{-3};h^{-3})_k}w^k,
\end{equation}
from which it follows that
\begin{equation}\label{eq:lowering}
D_{h} p_k^{(\beta)}=p_{k-1}^{(\beta)}.
\end{equation}

\begin{thm}\label{thm:cas-det-formula}
For each $n\geq1$, the function $\Phi_n(z;h)$
is expressed by the Casorati determinant
\begin{equation}\label{eq:determinant-formula}
\Phi_n(z;h)=
\det_{1\leq i,j\leq n}
\left({D_h}^{j-1}p_{2i-1}^{(i+1/2)}\right)
=
\det_{1\leq i,j\leq n}
\left(p_{2i-j}^{(i+1/2)}\right).
\end{equation}
Here the second equality follows from
{\rm(\ref{eq:lowering})}.
\end{thm}

The proof of Theorem~\ref{thm:cas-det-formula} is given in Sect.~\ref{sect:proof}.

\begin{cor} \label{cor:polynomiality}
For each $n\geq 0$, $\Phi_n(z;h)$ is a polynomial in $z$ of degree $n(n+1)/2$
with leading coefficient
$\ell_n(h)=
h^{\binom{n+1}{3}}/
\prod_{j=1}^{n}[2j-1]_h !!$.
Moreover, its monic normalization
${\ell_n(h)}^{-1}\Phi_n(z;h)$ belongs to
${\mathbb Z}[h,h^{-1}][z]$.
\end{cor}

\pf
The determinant formula (\ref{eq:determinant-formula})
shows that $\Phi_n(z;h)\in{\mathbb Q}(h)[z]$.
Let $d_n=\deg_z\Phi_n$ and denote by $\ell_n=\ell_n(h)$ the leading coefficient of $\Phi_n$.
Comparing the leading
terms in (\ref{eq:recursionforPhi}) for $n\geq1$, we obtain
\[
d_{n+1}+d_{n-1}=2d_n+1,\qquad
\frac{\ell_{n+1}\ell_{n-1}}{\ell_n^2}
=\frac{h^{d_n-d_{n-1}}}{[2n+1]_h}.
\]
Together with $\Phi_0=1$ and $\Phi_1=z+1$,
these relations give $d_n=n(n+1)/2$ and the desired
formula for $\ell_n$.

Put $P_n(z)=P_n(z;h)={\ell_n(h)}^{-1}\Phi_n(z;h)$.
The recurrence relation (\ref{eq:recursionforPhi})
then becomes
\begin{align*}
&h^{2n}(1-h)^2zP_{n+1}(z)P_{n-1}(hz)\\
&\quad=hP_n(z)P_n(hz)
-\bigl(h-(1-h)z\bigr)\bigl(1+h^n(1-h)z\bigr)
P_n(h^2z)P_n(z/h).
\end{align*}
Let $R={\mathbb Z}[h,h^{-1},(1-h)^{-1}]$ and
suppose that $P_{n-1},P_n\in R[z]$ for some $n\geq1$.
The above recurrence relation implies that
\[
zP_{n+1}(z)P_{n-1}(hz)\in R[z].
\]
Since $P_{n-1}(z)$ is monic, the leading coefficient
of $zP_{n-1}(hz)$ is $h^{d_{n-1}}$ and thus a unit in $R$.
As $P_{n+1}\in{\mathbb Q}(h)[z]$,
polynomial division in $R[z]$ yields
$P_{n+1}\in R[z]$.
Starting from $P_0=1$ and $P_1=z+1$,
we conclude by induction that $P_n\in R[z]$
for all $n\geq0$.

On the other hand, 
the coefficient
 of $z^j$ in
$p_k^{(\beta)}$ 
is given by
\[
c_j(h)=
\frac{1}{[j]_h!}
\prod_{r=0}^{k-j-1}
\frac{1-h^{-2(\beta+r)}}{1-h^{-3(r+1)}} \quad (0\leq j \leq k);
\]
see (\ref{eq:qLaguerre}).
Each $c_j(h)$ has at most a removable singularity at $h=1$.
Consequently, the second equality in (\ref{eq:determinant-formula})
implies that 
$\Phi_n$ is regular at $h = 1$.
Since $\ell_n(1)\ne0$, 
the same is true of $P_n$.
Combining this with $P_n \in R[z]$,
we conclude that  
$P_n\in{\mathbb Z}[h,h^{-1}][z]$
for all $n\geq0$.
\qed
\\

Finally, (\ref{eq:f-tau-sequence}), (\ref{eq:defofN}) and
(\ref{eq:normalized-tau}) give the following expression
for the algebraic solution of $q$-$P_{\rm III}(D_7)$
with parameter $a=-q^{n+1}$ $(n\in\mathbb Z)$:
\begin{equation}\label{eq:q-algebraic-solution}
f(t)=
-h^{n-1}(1-h)^2[2n+1]_h z
\frac{\Phi_{n+1}(z;h)\Phi_{n-1}(hz;h)}
{\Phi_n(z;h)\Phi_n(hz;h)},
\end{equation}
where $q=h^3$ and $qt=(1-h)^3z^3$.

\subsection{Continuous limit of  the determinant formula}
\label{subsec:det-continuous-limit}

Let us consider
the continuous limit $h\to1$ of the
Casorati determinant formula in Theorem~\ref{thm:cas-det-formula}.
Since $p_k^{(\beta)}(z;h)$ and $\Phi_n(z;h)$ are regular at $h=1$
(see the proof of Corollary~\ref{cor:polynomiality} and  (\ref{eq:reflectionforPhi})),
their limits are obtained simply by specializing to $h=1$.

First, dividing 
the recurrence relation (\ref{eq:recursionforPhi}) by $(1-h)^2$,
we obtain
\begin{align*}
&h^{n}[2n+1]_h z
\Phi_{n+1}(z)\Phi_{n-1}(hz)\\
&\quad
= \frac{h}{(1-h)^2} 
\left(   \Phi_n(z)\Phi_n(hz)
- \Phi_n(h^2z)\Phi_n(z/h)
\right)
+z(h^nz+[n+1]_h )\Phi_n(h^2z)\Phi_n(z/h),
\end{align*}
where $\Phi_{n}(z)=\Phi_{n}(z;h)$.  
Taking the limit $h \to 1$ as in Sect.~\ref{subsec:continuous-limit}, we arrive at the Toda-type recurrence relation
\begin{align} \nonumber
& (2n+1)z\Phi_{n+1}(z;1)\Phi_{n-1}(z;1) \\
 & \quad
 =
 -{{\cal D}_z}^2\Phi_n(z;1)\cdot\Phi_n(z;1)
 +z(z+n+1)\Phi_n(z;1)^2,
 \label{eq:classical-Toda}
\end{align}
where
${\cal D}_z$ denotes the Hirota derivative associated with
the Euler operator $\vartheta_z=z\,d/dz$.
The initial conditions are
$\Phi_{-1}(z;1)=\Phi_0(z;1)=1$.

Next, substituting $h=1$ in (\ref{eq:qLaguerre}),
we obtain
\begin{equation}\label{eq:Laguerre}
{\cal L}_k^{(\beta)}(z):=p_k^{(\beta)}(z;1)=
\begin{cases}
\displaystyle
\sum_{j=0}^k
\left(\frac{2}{3}\right)^{k-j}
\frac{(\beta)_{k-j}}{(k-j)!}
\frac{z^j}{j!}
& (k\geq0) \\
0 & (k<0)
\end{cases}
\end{equation}
where $(\beta)_m=\prod_{r=0}^{m-1}(\beta+r)$ 
is the Pochhammer symbol. 
For $k\geq0$, these polynomials are essentially 
Laguerre polynomials
and satisfy
\begin{equation}
 \frac{d}{dz}{\cal L}_k^{(\beta)}
 ={\cal L}_{k-1}^{(\beta)},
 \label{eq:classical-Laguerre-lowering}
\end{equation}
as is seen from the generating function
\begin{equation*}
 G_1^{(\beta)}(z,w)
 =\sum_{k=0}^{\infty}{\cal L}_k^{(\beta)}(z) w^k
 =\frac{e^{z w}}{\left(1-\frac{2}{3}w\right)^\beta}.
\end{equation*}
Since $D_h$ tends to $d/dz$ as $h\to1$,
Theorem~\ref{thm:cas-det-formula} reduces to the following.

\begin{cor}\label{cor:classical-Wronski}
For each $n\geq1$, the function $\Phi_n(z;1)$ is expressed
by the Wronski determinant
\begin{equation}
 \Phi_n(z;1)
 =\det_{1\leq i,j\leq n}
   \left(
     \left(\frac{d}{dz}\right)^{j-1}
     {\cal L}_{2i-1}^{(i+1/2)}
   \right)
 =\det_{1\leq i,j\leq n}
   \left({\cal L}_{2i-j}^{(i+1/2)}\right).
 \label{eq:classical-Wronski}
\end{equation}
Here the second equality follows from
{\rm(\ref{eq:classical-Laguerre-lowering})}.
\end{cor}

For each $n \geq 0$,
Corollary~\ref{cor:polynomiality} tells us that
$P_n(z;1)=(\prod_{j=1}^n(2j-1)!!) \Phi_n(z;1)$ 
is a monic polynomial in $z$ of degree $n(n+1)/2$ with integer coefficients.

Finally, we examine how the algebraic solutions 
(\ref{eq:q-algebraic-solution})
of
$q$-$P_{\rm III}(D_7)$ converge to those of
$P_{\rm III}(D_7)$ 
in the continuous limit.
Under the substitutions (\ref{eq:continuous-scaling}):
\[
  q=e^{\varepsilon}, \quad
  a=-e^{\alpha\varepsilon}, \quad
  t=\varepsilon^{3} x,
 \quad
  f=\varepsilon^2y,
\]
the relations $q=h^3$ and $qt=(1-h)^3z^3$
yield
\[1-h=-\frac{\varepsilon}{3}+O(\varepsilon^2),
\quad 
x=\frac{t}{\varepsilon^3}=\left(\frac{1-h}{\varepsilon h}\right)^3z^3.
\]
Therefore, taking the limit $\varepsilon \to 0$ in (\ref{eq:q-algebraic-solution}),
we obtain the algebraic solution of $P_{\rm III}(D_7)$
with parameter $\alpha=n+1$ of the form
\begin{equation}
y(x)=-\frac{2n+1}{9} z
 \frac{\Phi_{n+1}(z;1)\Phi_{n-1}(z;1)}
        {\Phi_n(z;1)^2},
\quad \text{where} \quad x=  -\frac{z^3}{27}.      
\end{equation}

\medskip

\begin{remark}\rm
The Wronski determinant formula in
Corollary~\ref{cor:classical-Wronski}
coincides, up to normalization, with that conjectured
in~\cite{OMK03}; see also~\cite[(3.18)--(3.19)]{NN13}.
Recently, another Wronski determinant formula involving
the asymptotic expansions of Airy functions was presented in \cite{HH25}.

The rightmost determinants in
(\ref{eq:determinant-formula}) and (\ref{eq:classical-Wronski})
are both specializations of the {\it ninth variation}
of Schur functions~\cite{M92} attached to the staircase partition.
In view of the close connection between Schur functions
and the KP hierarchy, 
it would be interesting to explore reductions
from infinite-dimensional integrable systems
to $q$-$P_{\rm III}(D_7)$ and $P_{\rm III}(D_7)$; cf. \cite{T09,T12}.
\end{remark}

%%%%%%%
%  Sect.4  %
%%%%%%%
\section{Proof of Theorem~\ref{thm:cas-det-formula}}
\label{sect:proof}

This section is devoted to proving Theorem~\ref{thm:cas-det-formula}.
We first establish a reduction formula for Casorati determinants
and introduce two lowering operators
for the $q$-analogue of Laguerre polynomials.
The Toda-type recurrence relation
(\ref{eq:recursionforPhi}) for the normalized $\tau$-sequence
associated with the algebraic solutions of $q$-$P_{\rm III}(D_7)$
then arises naturally from Jacobi's identity.
We also examine the continuous limit of the identities
involved in the proof.

\subsection{Basic identities for Casorati determinants}
%\subsection{Casorati determinants and their reduction formula}

The Casorati determinant of an $n$-tuple of functions
$u_i=u_i(z)$ $(1 \leq i \leq n)$
is defined by
\[
 \Cas(u_1,\ldots,u_n)
 =\det_{1\leq i,j\leq n}\left({D_h}^{j-1}u_i\right)
\]
with the convention $\Cas(\varnothing)=1$.
The following reduction formula
is elementary but
plays a crucial role in the proof of
Theorem~\ref{thm:cas-det-formula}.

\begin{lemma}
\label{lemma:cas-reduction}
Let $L$ be an $h$-difference operator of order $k${\rm:}
\[
 L=a(z){D_h}^k+\cdots
\]
with leading coefficient $a(z)$.
Let $u_i=u_i(z)$ $(1 \leq i \leq n)$ 
be an $n$-tuple of functions
such that $u_i \in \ker L$ $(1\leq i\leq k)$,
where $0\leq k\leq n-1$.
Then
\begin{equation}
 \Cas(u_1,\ldots,u_n)
 \prod_{j=0}^{n-k-1}a(h^jz)
 =
 \Cas(u_1,\ldots,u_k)
 \Cas(Lu_{k+1},\ldots,Lu_n).
 \label{eq:cas-reduction}
\end{equation}
\end{lemma}

\pf
We write
$ M=({D_h}^{j-1}u_i)_{1\leq i,j\leq n}$,
so that $\Cas(u_1,\ldots,u_n)=\det M$.
For $1\leq j\leq n-k$,
we have
\begin{equation} \label{eq:expansionofDL}
 {D_h}^{j-1}L=a(h^{j-1}z){D_h}^{k+j-1}+\text{lower-order terms in $D_h$}
\end{equation}
and thus there exists an upper triangular matrix of the form
\[
 P=
 \left(
 \begin{array}{c|cccc}
 I_k & * & * & \cdots & *\\ \hline
     & a(z) & * & \cdots & *\\
 O   &  & a(hz) & \ddots & \vdots\\
     & &  & \ddots & *\\
     &   &  &  & a(h^{n-k-1}z)
 \end{array}
 \right)
\]
such that
\[
 MP=
 \left(
\begin{array}{c|c}
\left(D_h^{j-1}u_i\right)_{
\begin{subarray}{l}
1\leq i\leq n  \\1\leq j\leq k
\end{subarray}
}
&
\left(D_h^{j-1}Lu_i\right)_{
\begin{subarray}{l}
1\leq i\leq n  \\1\leq j\leq n-k
\end{subarray}
}
\end{array}
\right).
\]
Here $I_k$ denotes an identity matrix of size $k$,
and the
$(i,k+j)$-entry of $P$ is 
the coefficient of ${D_h}^{i-1}$ in
(\ref{eq:expansionofDL}).
Since $u_i\in\ker L$ $(1\leq i\leq k)$,
the upper right $k\times(n-k)$ block of $MP$ vanishes.
Therefore
\[
 \det M\det P
 =\det(MP)
 =\Cas(u_1,\ldots,u_k)\Cas(Lu_{k+1},\ldots,Lu_n),
\]
which verifies (\ref{eq:cas-reduction}).
%which yields (\ref{eq:cas-reduction}).
\qed
\ \\

In particular, the case $k=0$ yields
\begin{equation}
 \Cas(au_1,\ldots,au_n)
 =
 \Cas(u_1,\ldots,u_n)
 \prod_{j=0}^{n-1}a(h^jz).
 \label{eq:cas-common-factor}
\end{equation}

We prepare 
a few further basic formulae for Casorati determinants
and their $h$-derivatives.
Writing $\boldsymbol{u}={}^{\rm T}(u_1,\ldots,u_n)$, we have
\[
 \Cas(u_1,\ldots,u_n)
 =\det(\boldsymbol{u},D_h\boldsymbol{u},
 %{D_h}^2\boldsymbol{u},
 \ldots,
 {D_h}^{n-1}\boldsymbol{u}).
\]
By elementary column operations using the relation
$\sigma_h{D_h}^j={D_h}^j-(1-h)z{D_h}^{j+1}$ $(j \geq 0)$,
which follows from the first identity in (\ref{eq:sigma&D}),
we verify for $0\leq r\leq n-1$ that
\begin{equation}
 \Cas(u_1,\ldots,u_n)
 =\det
 \Bigl(
\underbrace{
\sigma_h\boldsymbol{u}, \sigma_h{D_h}\boldsymbol{u},
 \ldots,
 \sigma_h{D_h}^{r-1}\boldsymbol{u}
 }_{r},
 \underbrace{
 {D_h}^r\boldsymbol{u},
 {D_h}^{r+1}\boldsymbol{u},
 \ldots,
 {D_h}^{n-1}\boldsymbol{u}
 }_{n-r}
 \Bigr).
 \label{eq:cas-shifted-columns}
\end{equation}
%Taking $r=n-1$  in (\ref{eq:cas-shifted-columns}),
When $r=n-1$,
the determinants representing 
$\Cas(u_1,\ldots,u_n)$ and $\sigma_h\Cas(u_1,\ldots,u_n)$ 
differ only in their last columns;
hence
\begin{equation}
 D_h
 \Cas
 (u_1,\ldots,u_n)
 =\det\Bigl(
 \underbrace{
 \sigma_h\boldsymbol{u},
 \sigma_h D_h\boldsymbol{u},
 \ldots,
 \sigma_h{D_h}^{n-2}\boldsymbol{u}
 }_{n-1},
 {D_h}^n\boldsymbol{u}
 \Bigr).
 \label{eq:cas-derivative}
\end{equation}

\subsection{A $q$-analogue of Laguerre polynomials and its lowering operators}

The generating function (\ref{eq:generating-function})
\[
 G_h^{(\beta)}(z,w)
 =\sum_{k=0}^\infty p_k^{(\beta)}(z)w^k
 =e_h(zw)\sum_{k=0}^\infty
 \frac{(h^{-2\beta};h^{-2})_k}
      {(h^{-3};h^{-3})_k}w^k
\]
satisfies 
\begin{align*}
 (1-h^{-2\beta})G_h^{(\beta+1)}(z,w)
 &=G_h^{(\beta)}(z,w)
 -h^{-2\beta}G_h^{(\beta)}(h^2z,h^{-2}w),
 \\
 (1-h^{-2\beta})wG_h^{(\beta+1)}(z,w)
 &=G_h^{(\beta)}(z,w)
 -G_h^{(\beta)}(h^3z,h^{-3}w).
\end{align*}
Comparing the coefficients of $w^m$ in the above relations
and using (\ref{eq:lowering}),
we find
\begin{equation} \label{eq:contiguity-pm}
\begin{aligned}
 (1-h^{-2\beta})p_m^{(\beta+1)}
 &=(1-h^{-2\beta-2m}\sigma_h^2)p_m^{(\beta)},
 \\
 (1-h^{-2\beta})D_h p_{m}^{(\beta+1)}
 &=(1-h^{-3m}\sigma_h^3)p_m^{(\beta)}.
\end{aligned}
\end{equation}
Subtracting the second relation from the first
and from its $\sigma_h$-shift, we obtain
\begin{align*}
 (1-h^{-2\beta})(1-D_h)p_m^{(\beta+1)}
 &=h^{-3m}\sigma_h^2
 (\sigma_h-h^{m-2\beta})p_m^{(\beta)},\\
 (1-h^{-2\beta})(\sigma_h-D_h)p_m^{(\beta+1)}
 &=\bigl\{\sigma_h-1
 +h^{-3m}(1-h^{m-2\beta})\sigma_h^3\bigr\}
 p_m^{(\beta)}.
\end{align*}
In view of $1-\sigma_h=(1-h)zD_h$ and (\ref{eq:lowering}),
if we specialize $\beta$ to $m/2$ ($m\geq1$), then
we arrive at the following formulae:
\begin{align} 
\label{eq:1-Dh}
 (1-D_h)p_m^{(m/2+1)}
 & =\frac{h^{-2m+2}}{[m]_h}z
 \sigma_h^2 p_{m-1}^{(m/2)}
 ,\\
 \label{eq:s-Dh}
 (\sigma_h-D_h)p_m^{(m/2+1)}
 &=
 \frac{h^m}{[m]_h}z
 p_{m-1}^{(m/2)}.
\end{align}

Let us now consider the sequence of polynomials
\[
 v_i(z)=p_{2i-1}^{(i+1/2)}(z)\quad(i\geq1)
\]
which generate the rows of the Casorati determinant
in (\ref{eq:determinant-formula}).
Note that $\deg_z v_i =2i-1$.
Formulae (\ref{eq:1-Dh}) and (\ref{eq:s-Dh}),
together with (\ref{eq:lowering}), 
lead us to  
introduce 
two second-order
$h$-difference operators $L_{\pm}$
that act as {\it lowering operators} for the sequence $\{v_i(z)\}_{i \geq 0}$
in the sense that 
\begin{equation} \label{eq:lowering-L}
\begin{aligned}
 L_{+}
&=D_h\circ z^{-1}\circ(1-D_h) : \quad
 v_i(z) \mapsto \frac{h^{-4i+6}}{[2i-1]_h}
 v_{i-1}(h^2z),
\\
L_{-}
 &=D_h\circ z^{-1}\circ(\sigma_h-D_h) :
 \quad
 v_i(z) \mapsto \frac{h^{2i-1}}{[2i-1]_h}
 v_{i-1}(z)
\end{aligned}
\end{equation}
for $i \geq 1$ with the convention $v_0(z) =0$.
It can be verified immediately from the definitions that
 \begin{equation}\label{eq:annihilation}
  L_{\pm} v_1 = 0, \quad L_{+} e_h =0,
\quad
L_{-} E_h =0
\end{equation}
since $v_1(z)=z+1$ and (\ref{eq:q-exp-id}) holds.
Furthermore, we observe that
\[
 L_{+} - L_{-} =(1-h)D_h^2
\]
and hence, by (\ref{eq:q-exp-id}), that 
\begin{equation}
L_{+}E_h=h(1-h)\sigma_h^2E_h,
\quad
 L_{-}e_h=-(1-h)e_h.
 \label{eq:L-q-exp}
\end{equation}
If we write
$L_\pm=a_\pm(z)D_h^2+\cdots$,
then the leading coefficients read
\begin{equation}
 a_+(z)=-\frac{1}{hz},
 \quad
 a_-(z)=-\frac{1+(1-h)hz}{hz}
 =-\frac{1}{hz} \frac{E_h(hz)}{E_h(h^2z)}.
 \label{eq:leading-coeff-L}
\end{equation}

\begin{remark}\rm
For general $\beta$, eliminating $p_m^{(\beta)}$
from (\ref{eq:contiguity-pm})
and replacing $\beta$ by $\beta-1$,
we obtain the third-order linear $h$-difference
equation
\begin{equation}
 \left(
 (1-h^{-2\beta-2m+2}\sigma_h^2)D_h
 -(1-h^{-3m}\sigma_h^3)
 \right)
  p_m^{(\beta)}=0.
 \label{eq:q-Laguerre-equation}
\end{equation}
\end{remark}

\subsection{From Jacobi's identity to the Toda-type equation}
\label{subsec:Jacobi-Toda}

For $n\geq 0$, 
consider the Casorati determinant
of order $n+2$: 
\[
 D=\Cas(e_h,E_h,v_1,\ldots,v_{n})=\det M,
\]
where (cf. (\ref{eq:cas-shifted-columns}))
\[
 M=
 \left(
 \begin{array}{cccc|cc}
 \sigma_h e_h
 &\sigma_h D_he_h
 &\cdots&
 \sigma_h {D_h}^{n-1} e_h
 &{D_h}^{n}e_h
 &{D_h}^{n+1}e_h
 \\
 \sigma_h E_h
 &\sigma_h D_h E_h
 &\cdots&
 \sigma_h {D_h}^{n-1} E_h
 &{D_h}^{n}E_h
 &{D_h}^{n+1}E_h
 \\
 \hline
 \sigma_h v_1
 &\sigma_h D_h v_1
 &\cdots&
 \sigma_h {D_h}^{n-1} v_1
 &{D_h}^{n}v_1
 &{D_h}^{n+1}v_1
 \\
 \vdots & \vdots & \ddots&\vdots&\vdots&\vdots
 \\
 \sigma_h v_{n}
 &\sigma_h D_h v_{n}
 &\cdots&
 \sigma_h {D_h}^{n-1} v_{n}
 &{D_h}^{n}v_{n}
 &{D_h}^{n+1}v_{n}
 \end{array}
 \right),  \quad
 v_i(z)=p_{2i-1}^{(i+1/2)}(z).
\]
Denote by 
$D[i_1, \ldots, i_r ; j_1, \ldots , j_r]$
the minor of $M$ obtained by deleting
rows $i_1, \ldots, i_r$
and columns $j_1, \ldots, j_r$.
We shall apply Jacobi's identity:
\begin{equation}
\label{eq:cas-Jacobi}
D\,D[1,2;n+1,n+2]
 =
 D[1;n+1]D[2;n+2]
 -
 D[1;n+2]D[2;n+1].
\end{equation}

First, we observe from (\ref{eq:cas-shifted-columns})
that
\begin{equation}
 \begin{aligned}
 D[1,2;n+1,n+2]&=\sigma_h \Cas(v_1,\ldots,v_n),
 \\
 D[1;n+2]&=\Cas(E_h,v_1,\ldots,v_{n}),
 \\
 D[2;n+2]
&=\Cas(e_h,v_1,\ldots,v_{n})
 \end{aligned}
 \label{eq:cas-basic-minors}
\end{equation}
and from (\ref{eq:cas-derivative}) that
\begin{equation}
\label{eq:cas-basic-minors-Dh}
D[i;n+1]=D_hD[i;n+2] \quad (i=1,2).
\end{equation}

Next, we reduce the Casorati determinants
involving
one or both of 
the $h$-exponential functions
$e_h(z)$ and $E_h(z)$
by means of the lowering
operators $L_\pm$.
For $m \geq 0$, put 
\[
 %C_m(z)=
 C_m(z;h)=\Cas(v_1,\ldots,v_m)
\]
and
\[
 A_{+,m}(z;h)
 =\frac{(-z)^m h^{-\binom{m}{2}}}{[2m-1]_h!!}e_h(z),
 \quad
 A_{-,m}(z;h)
 =\frac{(-z)^m h^{m^2+\binom{m}{2}}}{[2m-1]_h!!}
 E_h( h^m z).
\]
Note that $C_m(z;h)$  is regular at $h=1$,
and so is each coefficient in the power series expansion of $A_{\pm,m}(z;h)$ in $z$.
We suppress the dependence on $h$ whenever
no confusion can arise;
e.g., we write $C_m(z)$ for $C_m(z;h)$.

\begin{lemma}  \label{lemma:key}
The following identities hold{\rm :}
\begin{equation} \label{eq:cas-exp-reductions}
\begin{aligned}
\Cas(e_h,v_1,\ldots,v_{n})&=A_{+,n}(z) \,
  C_{n-1}(h^2 z),
\\
 \Cas(E_h,v_1,\ldots,v_{n})&=A_{-,n}(z) \, 
  C_{n-1}(z)
 \end{aligned}
\end{equation}
 for $n \geq 1$ and 
 \begin{equation} \label{eq:cas-two-exp-reductions}
 \Cas(e_h,E_h,v_1,\ldots,v_{n})
 =(1-h)z \, A_{+,n-1}(z) \, A_{-,n}(hz) \,
 C_{n-2}(h^2z)
\end{equation}
 for $n\geq 2$.
\end{lemma}

\pf 
From $v_1=z+1$ and $D_h e_h=e_h$, we find
\[
\Cas(e_h,v_1)=\begin{vmatrix}
 e_h & e_h\\
 z+1 & 1
 \end{vmatrix}
 =-ze_h(z)
\]
and
similarly
$\Cas(E_h,v_1)=-hz E_h(hz)$;
recall (\ref{eq:sigma&D}) and (\ref{eq:q-exp-id}).
These verify the first two identities for $n=1$.
For $n\geq2$, noting that the second-order
$h$-difference operator
$L_{+} = a_{+}(z) {D_h}^2+ \cdots$ annihilates $e_h$ and $v_1$,
we apply Lemma~\ref{lemma:cas-reduction} with $L=L_+$
to obtain
\begin{align*}
\Cas(e_h,v_1,\ldots,v_{n})
\prod_{j=0}^{n-2} a_{+}(h^jz)
&=\Cas(e_h,v_1) \Cas(L_{+} v_2, \ldots,L_{+} v_{n} ).
\end{align*}
By the lowering relation (\ref{eq:lowering-L}) 
for $L_+$
and the third identity in (\ref{eq:sigma&D}),
we have
\begin{align*}
 \Cas(L_+v_2,\ldots,L_+v_n)
 &=
 \Cas({\sigma_h}^2v_1,\ldots,{\sigma_h}^2v_{n-1})
 \prod_{j=2}^{n}\frac{h^{-4j+6}}{[2j-1]_h}\\
 &=
 C_{n-1}(h^2z)
 \prod_{j=2}^{n}\frac{h^{-2j+2}}{[2j-1]_h}.
\end{align*}
Combining the above formulae and substituting 
$a_+(z)=-1/(hz)$ (see (\ref{eq:leading-coeff-L})), 
we arrive at the first identity in (\ref{eq:cas-exp-reductions}).
The second identity in (\ref{eq:cas-exp-reductions})
is obtained in a similar manner by using $L_-$.

To verify (\ref{eq:cas-two-exp-reductions}), we begin by permuting the rows  so that
\[
 \Cas(e_h,E_h,v_1,v_2, \ldots,v_n)
 =\Cas(E_h,v_1, e_h, v_2,\ldots,v_n).
\]
Since $L_{-}$ annihilates $E_h$ and $v_1$,
it follows from Lemma~\ref{lemma:cas-reduction} with $L=L_-$
that
\[
 \Cas(E_h,v_1,e_h, v_2, \ldots,v_n)
 \prod_{j=0}^{n-1}a_-(h^jz)
 =
 \Cas(E_h,v_1)
 \Cas(L_-e_h,L_-v_2,\ldots,L_-v_n).
 \]
 Note here that (see (\ref{eq:leading-coeff-L}))
 \[
 \prod_{j=0}^{n-1}a_-(h^jz)
 =
 \frac{h^{-\binom{n+1}{2}}}{(-z)^n}
 \prod_{j=0}^{n-1}
 \frac{E_h(h^{j+1}z)}{E_h(h^{j+2}z)}
 =
 \frac{h^{-\binom{n+1}{2}}}{(-z)^n}
 \frac{E_h(hz)}{E_h(h^{n+1}z)}.
\]
By (\ref{eq:L-q-exp}) and the lowering relation (\ref{eq:lowering-L}) 
for $L_-$,
we have
\[
\Cas(L_-e_h,L_-v_2,\ldots,L_-v_{n})
=- \Cas(e_h,v_1,\ldots,v_{n-1}) \,
(1-h)
\prod_{j=2}^{n} \frac{h^{2j-1}}{[2j-1]_h}.
\] 
The first identity in (\ref{eq:cas-exp-reductions})
with $n$ replaced by $n-1$ shows that
\[
\Cas(e_h,v_1,\ldots,v_{n-1}) 
=A_{+,n-1}(z)C_{n-2}(h^2z).
\]
Combining the above formulae yields
(\ref{eq:cas-two-exp-reductions}).
\qed
\\

Finally, we return to Jacobi's identity
(\ref{eq:cas-Jacobi}).
Fix $ n \geq 2$.
Using
 Lemma~\ref{lemma:key} together with 
(\ref{eq:cas-basic-minors}) and
(\ref{eq:cas-basic-minors-Dh}),
we have
\begin{align*}
 \mathrm{LHS}
 &=(1-h)z\, A_{+,n-1}(z) A_{-,n}(hz)
 C_{n-2}(h^2z) \cdot C_n(hz),\\
 \mathrm{RHS}
 &=
 (D_hD[1;n+2])D[2;n+2]
 -D[1;n+2](D_hD[2;n+2])
 \\
 &=\frac{
 D[1;n+2](\sigma_h D[2;n+2])
 -(\sigma_h D[1;n+2])D[2;n+2]
 }{(1-h)z}\\
 &=\frac{
 A_{-,n}(z)C_{n-1}(z)\cdot
 A_{+,n}(hz)C_{n-1}(h^3z)
 -A_{-,n}(hz)C_{n-1}(hz)\cdot
 A_{+,n}(z)C_{n-1}(h^2z)
 }{(1-h)z}.
\end{align*}
Equating the two expressions and dividing by
$-A_{+,n}(z)A_{-,n}(hz)/((1-h)z)$,
we have
\begin{align*}
 -(1-h)^2z^2\frac{A_{+,n-1}(z)}{A_{+,n}(z)}
 C_n(hz)C_{n-2}(h^2z)
 &=
 C_{n-1}(hz)C_{n-1}(h^2z) \\
& \quad -
 \frac{A_{+,n}(hz)A_{-,n}(z)}
 {A_{+,n}(z)A_{-,n}(hz)}
 C_{n-1}(z)C_{n-1}(h^3z).
\end{align*}
The definitions of $A_{\pm,n}(z)$ give 
\[
 \frac{A_{+,n-1}(z)}{A_{+,n}(z)}
 =-\frac{h^{n-1}[2n-1]_h}{z},
 \quad
 \frac{A_{+,n}(hz)A_{-,n}(z)}
 {A_{+,n}(z)A_{-,n}(hz)}
 =(1-(1-h)z)(1+h^n(1-h)z).
\]
Substituting these expressions and replacing
$n$ by $n+1$ and $z$ by $z/h$,
we recover the Toda-type equation
(\ref{eq:recursionforPhi}) with $C_n$ in place of $\Phi_n$.

Since $C_0(z)=\Phi_0(z)=1$ and
$C_1(z)=\Phi_1(z)=z+1$,
we conclude by induction that
$C_n(z)=\Phi_n(z)$ for all $n\geq0$.
The proof of Theorem~\ref{thm:cas-det-formula}
is now complete.

\subsection{Continuous limit of the proof}
\label{subsec:limit-of-proof}

We examine the continuous limit of the identities
underlying the proof of
Theorem~\ref{thm:cas-det-formula}.
Although the Wronski determinant formula
for the algebraic solutions of $P_{\rm III}(D_7)$
(Corollary~\ref{cor:classical-Wronski}) 
has already been established
via the continuous limit,
we shall also see that the limiting identities provide 
a direct proof of this formula.

As $h\to1$, the two lowering operators $L_\pm$
coalesce into a single second-order differential operator
(cf. (\ref{eq:lowering-L}))
\[
 L=\frac{d}{dz}\circ z^{-1}\circ
 \left(1-\frac{d}{dz}\right): \quad V_i(z) \mapsto 
 \frac{1}{2i-1} V_{i-1}(z),
\]
where
\[
 V_i(z)={\cal L}_{2i-1}^{(i+1/2)}(z) \quad (i\geq1)
 \quad \text{and}
 \quad V_0(z)=0.
\]
The two $h$-exponential functions $e_h(z)$ and $E_h(z)$
also coalesce into a single function $e^z$ as $h\to1$.
In addition, we have
\begin{equation}  \label{eq:exp-difference-limit}
\lim_{h\to1}
\frac{e_h(z)-E_h(z)}{1-h}
=\lim_{h\to1}
\sum_{k=0}^{\infty}
\frac{1-h^{\binom{k}{2}} }{1-h}
\cdot
\frac{z^k}{[k]_h!}
=\sum_{k=2}^{\infty}\binom{k}{2}
\frac{z^k}{k!}
=\frac{1}{2} z^2e^z.
\end{equation}
In the limit $h \to 1$,
the relations
(cf. (\ref{eq:annihilation}) and (\ref{eq:L-q-exp}))
\[
 L_{-} E_h=0 \quad \text{and}
 \quad
 L_-\left(\frac{e_h-E_h}{1-h}\right)=-e_h
\]
reduce to
\[
 L(e^z)=0\quad \text{and}
 \quad
 L\left(\frac{1}{2}z^2e^z\right)=-e^z,
\]
respectively.

The Wronski determinant of an $n$-tuple of functions
$u_i=u_i(z)$ ($1\leq i\leq n$) is defined by
\[
 \Wron(u_1,\ldots,u_n)
 =\det_{1\leq i,j\leq n}
 \left(\left(\frac{d}{dz}\right)^{j-1}u_i\right)
\]
with the convention $\Wron(\varnothing)=1$.
The reduction formula 
(\ref{eq:cas-reduction}) in Lemma~\ref{lemma:cas-reduction}
remains valid 
in the limit $h \to 1$,
%in the continuous limit $h \to 1$,
with $\Cas(\cdot)$ and $D_h$ replaced by
$\Wron(\cdot)$ and $d/dz$, respectively.

Specializing to $h=1$ in the definitions of $C_m$ and $A_{\pm,m}$
yields
\[
 C_m(z;1)=\Wron(V_1,\ldots,V_m)
\]
and
\[
A_m(z) \stackrel{\rm def}{=} A_{+,m}(z;1)=A_{-,m}(z;1)
 =\frac{(-z)^m}{(2m-1)!!}e^z.
\]
The two identities (\ref{eq:cas-exp-reductions})
in Lemma~\ref{lemma:key}
thus
coalesce into a single one
\begin{equation} \label{eq:wronski-exp-reductions-1}
 \Wron(e^z,V_1,\ldots,V_n)
 =A_n(z)C_{n-1}(z;1)
\end{equation}
for $n\geq 1$.
In addition, taking the limit of their difference
divided by $1-h$, we obtain
\begin{align}  \nonumber
 \Wron\left(\frac12 z^2e^z,V_1,\ldots,V_n\right)
 &=
 \lim_{h\to1}
 \frac{A_{+,n}(z;h)C_{n-1}(h^2z;h)
       -A_{-,n}(z;h)C_{n-1}(z;h)}{1-h}
 \\
 &=
 A_n(z)\left(
 \frac{z^2}{2}+n(z+2n-1)-2 z \frac{d}{dz}
 \right)C_{n-1}(z;1).
  \label{eq:wronski-exp-reductions-2}
\end{align}
Here we have used the following expansion in $1-h$:
\begin{align*}
 \frac{A_{-,n}(z;h)}{A_{+,n}(z;h)}
 &=
  \frac{h^{n(2n-1)}}{(-(1-h)z;h)_n}\frac{E_h(z)}{e_h(z)}
 \\
 &=\left(1-n(z+2n-1)(1-h)\right)
 \left(1-\frac{z^2}{2}(1-h)\right)
 +o(1-h)
 \\
 &=
 1-(1-h)\left(\frac{z^2}{2}+n(z+2n-1)\right)
 +o(1-h),
\end{align*}
which is deduced from (\ref{eq:exp-difference-limit})
and
\[
 \left.
 \frac{d}{dh}
 \frac{h^{n(2n-1)}}{(-(1-h)z;h)_n}
 \right|_{h=1}
 =n(z+2n-1).
\]
By elementary row operations,  
(\ref{eq:cas-two-exp-reductions}) is rewritten as
 \[
 \Cas\left(\frac{e_h-E_h}{1-h},
 E_h,v_1,\ldots,v_n\right)
 =z \, A_{+,n-1}(z;h) \, A_{-,n}(hz;h) \,
 C_{n-2}(h^2z;h).
\]
Taking the limit $h \to 1$, we obtain
\begin{equation}
 \Wron\left(\frac12 z^2e^z,e^z,V_1,\ldots,V_n\right)
 =z\,A_{n-1}(z)A_n(z)C_{n-2}(z;1)
 \label{eq:wronski-two-exp-reductions}
\end{equation}
for $n\geq2$.
Note that (\ref{eq:wronski-exp-reductions-1}) and
(\ref{eq:wronski-two-exp-reductions})
can also be verified directly by means of
the lowering operator $L$ and the Wronski counterpart
of Lemma~\ref{lemma:cas-reduction}.
However, the same argument does not apply directly
to (\ref{eq:wronski-exp-reductions-2});
its derivation via the $q$-analogue is rather straightforward.

Finally, we consider Jacobi's identity  (\ref{eq:cas-Jacobi}) for
the Wronski determinant of order $n+2$:
\[
 D=\Wron\left(\frac12 z^2e^z,e^z,V_1,\ldots,V_n\right).
\]
%where $n \geq 2$.
With the same notation for the minors
as in Sect.~\ref{subsec:Jacobi-Toda}, we have
\begin{align*}
 D[1,2;n+1,n+2]&=C_n(z;1),\\
 D[1;n+2]&=\Wron(e^z,V_1,\ldots,V_n),\\
 D[2;n+2]&=\Wron\left(\frac12 z^2e^z,V_1,\ldots,V_n\right)
\end{align*}
and
\[
 D[i;n+1]=\frac{d}{dz}D[i;n+2]
 \quad (i=1,2).
\]
Fix $n \geq 2$.
Substituting
 (\ref{eq:wronski-exp-reductions-1})--(\ref{eq:wronski-two-exp-reductions})
into Jacobi's identity, 
%and dividing by $A_n(z)^2$,
we obtain
\begin{align*}
 \mathrm{LHS}
 &= z\, A_{n-1}(z) A_{n}(z) \,
 C_{n-2}(z;1) \cdot C_n(z;1),\\
 \mathrm{RHS}
 &=
 \frac{d D[1;n+2]}{dz}D[2;n+2]
 -D[1;n+2] \frac{d D[2;n+2]}{dz}\\
 &=\frac{A_n(z)^2}{z} \,
 {\cal D}_z C_{n-1}(z;1) \cdot \left(\left(
  \frac{z^2}{2}+n(z+2n-1)-2 z \frac{d}{dz}
 \right)C_{n-1}(z;1)
 \right),
 \end{align*}
where
${\cal D}_z$ denotes the Hirota derivative associated with
the Euler operator $\vartheta_z=z\,d/dz$.
By the Leibniz rule,
the identity
\[
 {\cal D}_z F\cdot
 (G-2\vartheta_z)F 
 =
 {\cal D}_z^2 F\cdot F-(\vartheta_z G)F^2
\]
holds
for arbitrary functions $F$ and $G$.
In view of 
\[
 \frac{A_{n-1}(z)}{A_n(z)}=-\frac{2n-1}{z},
\]
equating the two expressions and dividing by
$-A_n(z)^2/z$
yields
\begin{align*}
& (2n-1)zC_{n-2}(z;1)C_n(z;1) \\
 & \quad
 =
 -{\cal D}_z^2
 C_{n-1}(z;1)\cdot C_{n-1}(z;1)+z(z+n)C_{n-1}(z;1)^2,
\end{align*}
which is precisely the Toda-type recurrence relation
(\ref{eq:classical-Toda})
with $\Phi_n(z;1)$ replaced by $C_n(z;1)$
and $n$ by $n-1$.

Since $C_0(z;1)=\Phi_0(z;1)=1$ and
$C_1(z;1)=\Phi_1(z;1)=z+1$,
we conclude by induction that
$C_n(z;1)=\Phi_n(z;1)$ for all $n\geq0$.
Thus Corollary~\ref{cor:classical-Wronski}
has been reestablished; 
cf. Sect.~\ref{subsec:det-continuous-limit}.

\small
\paragraph{\it Acknowledgement.}
This work was supported by
Aoyama Gakuin University Research Institute grant
program for creation of innovative research (2025).

%%%%%%%%
% Appendix %
%%%%%%%%
\appendix
\section{Centralizer of the half-translation $S=\pi s_4s_3$ in $\widetilde W(A_4^{(1)})$}

In this appendix we prove  Theorem~\ref{thm:centralizer}.

Consider the affine space
\[E=\{{\boldsymbol x}=(x_1,\ldots,x_5)\in{\mathbb R}^5
 \mid x_1+\cdots+x_5=0\}.
 \]
 Let $s_i$ be the reflection in the hyperplane $x_{i}=x_{i+1}$ for $1\leq i\leq4$, and $s_0$ the reflection in $x_5=x_1-1$.
These reflections generate the affine Weyl group
$W(A_4^{(1)})=\langle s_0, \ldots, s_4\rangle$.
The action of the diagram automorphisms $\iota$ and $\pi$
is defined by
\[
 \begin{aligned}
 \iota({\boldsymbol x})
 &=-(x_5,x_4,x_3,x_2,x_1),
 \\
 \pi({\boldsymbol x})
 &=(x_3,x_4,x_5,x_1-1,x_2-1)
 +\frac25(1,1,1,1,1).
 \end{aligned}
\]
The extended affine Weyl group
\[
 G=\widetilde W(A_4^{(1)})
 =\langle s_0,\ldots,s_4,\iota,\pi\rangle
\]
acts faithfully on $E$ from the left.
Introduce the weight lattice
\[
 P=\{{\boldsymbol\lambda}=(\lambda_1, \ldots, \lambda_5)\in E\mid
 \lambda_i-\lambda_j\in{\mathbb Z}
 \quad(1\leq i,j\leq5)\}.
\]
Then every element $g\in G$ 
can be written uniquely in the form
\[
 g({\boldsymbol x})
 =\varepsilon \, \sigma({\boldsymbol x})+{\boldsymbol\lambda},
\]
where  ${\boldsymbol \lambda} \in P$, $\varepsilon=\pm1$, and 
$\sigma\in\mathfrak S_5$ permutes the coordinates.
See e.g. \cite{B}.

For the half-translation $S=\pi s_4s_3 \in G$,
we have
\begin{align*}
 S({\boldsymbol x})
 &=(x_4,x_5,x_3,x_1,x_2)+\frac{1}{5}(2,2,2,-3,-3),
 \\
 S^2({\boldsymbol x})
 &={\boldsymbol x}+\frac{1}{5}(-1,-1,4,-1,-1).
\end{align*}

%%%%
\medskip
\noindent
{\it Proof of Theorem~\ref{thm:centralizer}.}\quad
Suppose that $g\in C_G(S)$.
Then $gS^2=S^2g$, which is equivalent to
\[
 \varepsilon\,\sigma(-1,-1,4,-1,-1)
 =(-1,-1,4,-1,-1);
\]
hence $\varepsilon=1$ and $\sigma(3)=3$.

Comparing the linear parts of $gS$ and $Sg$,
we observe that $\sigma$ commutes with the permutation
$(1\,4)(2\,5)$; 
thus $\sigma$ either preserves each of the two pairs
$\{1,4\}$ and $\{2,5\}$ or interchanges them.
Put $r=s_1s_4$ and $\rho=\pi^3s_3$.
It is readily seen that $\rho^2=S$
and 
\begin{equation}
\label{eq:rel-centra}
 r^2=1, \quad r\rho^2=\rho^2r.
\end{equation}
In particular, $\langle r,\rho\rangle \subseteq C_G(S)$.
The linear parts of $r$ and $r \rho$, i.e.
$(1\,2)(4\,5)$ and $(1\,4)$, 
generate all such permutations $\sigma$.
 We can thus choose $h\in\langle r,\rho\rangle$
with the same linear part as $g$.
Replacing $g$ by $h^{-1}g$, we may assume that
$g$ is a translation, i.e. $g({\boldsymbol x})={\boldsymbol x}+{\boldsymbol\lambda}$ for some ${\boldsymbol\lambda}\in P$.

A comparison of the translation parts of $gS$ and $Sg$
yields 
 $\lambda_1=\lambda_4$ and $\lambda_2=\lambda_5$.
Under the constraint
$\lambda_1+\cdots+\lambda_5=0$,
such a vector ${\boldsymbol\lambda}\in P$ 
is uniquely determined by two integers, e.g.
$\lambda_2-\lambda_1$ and $\lambda_3-\lambda_2$.
Since 
$(r\rho)^2$ and $S^2$  
are translations  by $(-3,2,2,-3,2)/5$ and $(-1,-1,4,-1,-1)/5$,
respectively,
we find
\[
g=(r\rho)^{2(\lambda_2-\lambda_1)}
 S^{2(\lambda_3-\lambda_2)} \in \langle r,\rho\rangle,
\]
so that 
 $C_G(S)=\langle r,\rho\rangle$.

Next we establish the isomorphism
$C_G(S)/\langle S\rangle \simeq \widetilde W(A_1^{(1)})$.
The relations $r^2=1$ and $\rho^2=S$ 
reduce to
$[r]^2=[\rho]^2=1$.
Moreover, $[r][\rho]$ has infinite order
because the translation vectors of
$(r \rho)^2$ and $S^2$ are linearly independent.
Therefore, 
the quotient group is the infinite dihedral group
\begin{equation} \label{eq:pre-quotient}
 C_G(S)/\langle S\rangle
 =\left\langle [r],[\rho]\ \middle|\
 [r]^2=[\rho]^2=1\right\rangle.
\end{equation}
This is precisely the presentation of
$\widetilde W(A_1^{(1)})$ in terms of a simple reflection
$[r]$ and the diagram automorphism $[\rho]$.
The other simple reflection is $[\rho]^{-1}[r][\rho]$.

Finally we verify that there are no independent relations in $C_G(S)$
other than (\ref{eq:rel-centra}).
Any relation reduces via (\ref{eq:rel-centra})
to the form $\rho^{2k}w=1$, 
where $k \in {\mathbb Z}$ and 
$w$ is a word in $r$ and $\rho$ with no two consecutive letters equal.
The presentation (\ref{eq:pre-quotient}) implies that $[w]=1$ and hence that $w$ is the empty word.
Since $\rho^2=S$ is of infinite order, we conclude that $k=0$.
This completes the proof. \qed


\begin{thebibliography}{99}

\bibitem{B}
Bourbaki, N.:
Lie Groups and Lie Algebras,
Chapters 4--6.
Springer-Verlag, Berlin (2002)

%\bibitem{K02}
%Kajiwara, K.:
%Determinant formula for Ohyama polynomials.
%Talk at the Summer Seminar on Functional Equations,
%Tateshina, Japan, 1--4 August 2002.

\bibitem{HH25}
Harrow, J.~W.~E.,  Hone, A.~N.~W.:
Confluent Darboux transformations and Wronskians for algebraic
solutions of the Painlev\'e III ($D_7$) equation.
Mathematics 
{\bf 13}, 2236 (2025)

\bibitem{KNT11}
Kajiwara, K., Nakazono, N., Tsuda, T.:
Projective reduction of the discrete Painlev\'e
system of type $(A_2+A_1)^{(1)}$.
Int. Math. Res. Not. 
{\bf 2011}, 930--966 (2011)

\bibitem{M92}
Macdonald, I.~G.:
Schur functions: theme and variations.
S\'em. Lothar. Combin. {\bf 28}, 5--39 (1992)

\bibitem{NN13}
Nakazono, N.,  Nishioka, S.:
Solutions to a $q$-analog of the Painlev\'e III Equation of Type $D_7^{(1)}$.
Funkcial. Ekvac. 
{\bf 56}, 415--439 (2013)

\bibitem{OMK03}
Ohta, Y., Masuda, T., Kajiwara, K.:
Determinant solutions of the Toda lattice equation
and Ohyama polynomials.
Talk at the MSJ Autumn Meeting 2003,
Chiba University.

\bibitem{OKSO06}
Ohyama, Y.,  Kawamuko, H.,  Sakai, H.,  Okamoto, K.:
Studies on the Painlev\'e equations, V, third Painlev\'e equations
of special type $P_{\rm III}(D_7)$ and $P_{\rm III}(D_8)$.
J. Math. Sci. Univ. Tokyo
{\bf 13}, 145--204 (2006)

\bibitem{RGO01}
Ramani, A., Grammaticos, B., Ohta, Y.: 
The $q$-Painlev\'e V equation and its geometrical description. 
J. Phys. A: Math. Gen. 
{\bf 34}, 2505--2513 (2001)

\bibitem{STT02}
Saito, M.-H., Takebe, T., Terajima, H.:
Deformation of Okamoto--Painlev\'e pairs and
Painlev\'e equations.
J. Algebraic Geom.
{\bf 11}, 311--362 (2002)

\bibitem{S01}
Sakai, H.: 
Rational surfaces associated with affine root systems and geometry of the Painlev\'e equations. 
Comm. Math. Phys. {\bf 220}, 165--229 (2001)

\bibitem{T06a}
Tsuda, T.:
Tau functions of $q$-Painlev\'e III and IV equations.
Lett. Math. Phys. 
{\bf 75}, 39--47  (2006) 

\bibitem{T09}
Tsuda, T.:
Universal character and $q$-difference Painlev\'e equations.
Math. Ann. {\bf 345}, 395--415 (2009)

\bibitem{T12}
Tsuda, T.:
From KP/UC hierarchies to Painlev\'e equations.
Int. J. Math. {\bf 23}, 1250010 (2012)

\end{thebibliography}
\end{document}